\documentclass[preprintnumbers,superscriptaddress,amsmath,amssymb,twocolumn]{revtex4-2}
\usepackage{float}
\usepackage{graphicx}
\usepackage{dcolumn}
\usepackage{bm}
\usepackage{epstopdf}
\usepackage{xcolor}
\usepackage{textcomp}
\usepackage{soul}
\usepackage{csquotes}
\usepackage{amsbsy}
\usepackage{amssymb}
\usepackage{mathrsfs} 
\usepackage{amsmath}
\usepackage{bigints} 
\usepackage{amsthm,amssymb} 
\usepackage[utf8]{inputenc}
\usepackage[shortlabels]{enumitem}
\usepackage{float}
\usepackage{mathrsfs,bigints,mathtools,dsfont}
\usepackage[colorlinks=true,linkcolor=blue,citecolor=blue]{hyperref}%
\usepackage[toc]{appendix}
\usepackage{lineno}

\begin{document}
\title{Master stability theory for topological signals coupled via up and down Hodge Laplacians}
\author{Palash Kumar Pal}\email{palpalash93@gmail.com}
\affiliation{Physics and Applied Mathematics Unit, Indian Statistical Institute, 203 B. T. Road, Kolkata 700108, India}
\author{Timoteo Carletti}\email{timoteo.carletti@unamur.be}
\affiliation{naXys, Namur Institute for Complex Systems, University of Namur, Belgium}
\author{Dibakar Ghosh}\email{dibakar@isical.ac.in}
\affiliation{Physics and Applied Mathematics Unit, Indian Statistical Institute, 203 B. T. Road, Kolkata 700108, India}	
\begin{abstract}
We develop a general framework for the global synchronization of topological signals defined as $k$-cochains on simplicial and cell complexes. Interactions between simplices are mediated by down and up Hodge-Laplacians, each associated with an independent coupling strength. We show that the existence of the synchronous manifold depends on the presence of a homogeneous vector in the kernel of the Hodge-Laplacian matrix, thereby defining topology-dependent synchronization patterns. Furthermore, we derive a generalized master stability framework in which perturbations decompose into harmonic and transverse modes associated with the Hodge-Laplacian spectrum. The transverse modes determine the conditions required for global synchronization. To illustrate the proposed theory, we consider Stuart-Landau oscillators anchored to $k$-simplices and develop a complete description of synchronization in the space of coupling parameters. In the case of oscillators defined on $2$-simplices (triangles), we obtain a rich behavior governed by the interplay between the two coupling channels. Cooperative interactions promote synchronization, whereas competitive interactions induce instability. The theoretical stability analysis identifies the regions of stable synchronization and is in excellent agreement with numerical simulations.
\end{abstract}

\maketitle

\section{Introduction}

\label{sec:intro}
Higher-order networks, such as simplicial complexes and hypergraphs~\cite{battiston2020networks,bianconi2021higher,majhi2022dynamics,bick2023higher}
provide a powerful framework to encode interactions that extend beyond pairwise ones. Unlike traditional network models, the former naturally capture multi-body, i.e., group-based interactions, making them particularly suitable for describing complex systems ranging from brain networks
\cite{majhi2024patterns,kurkin2024beyond}
to social and collective systems
\cite{battiston2021physics,cencetti2021temporal,alvarez2021evolutionary}. Higher-order structures have been shown to fundamentally modify dynamical
processes, by including diffusion \cite{millan2021local}, contagion \cite{ferraz2024contagion,chowdhary2021simplicial}, consensus formation \cite{neuhauser2021consensus,schawe2022higher}, and synchronization \cite{skardal2020higher,skardal2021higher}, by introducing interaction pathways that cannot be reduced to pairwise approximations~\cite{Abiad_2026}. 

Beyond structural generalizations, higher-order networks also allow for the definition of topological signals \cite{millan2020explosive,ghorbanchian2021higher,carletti2023global,giambagli2022diffusion,arnaudon2022connecting,nurisso2024unified,calmon2023dirac,calmon2023local,torres2020simplicial,krishnagopal2023topology,gong2024higher,muolo2024three,schaub2021signal,barbarossa2020topological,ziegler2022balanced,millan2025topology}, i.e., dynamical variables defined on simplexes of different dimensions, e.g., nodes, links, triangles and so on. In this framework, node signals are associated with $0$-simplexes, link signals with $1$-simplexes, and higher-dimensional signals with triangles or higher-order simplexes. Examples include edge flows in transportation networks \cite{katifori2010damage}, traffic flow and density on road segments, which are described as link‐level dynamics \cite{astarita2002node,tadic2007transport}. Similarly, in power grids, the key dynamical variables are phase differences and power flows along transmission lines, which can be interpreted as edge signals \cite{dorfler2013synchronization}. Synaptic signals at the level of brain regions \cite{faskowitz2022edges,menesse2025astrocyte}. Beyond links, higher-order coordination and group dynamics in neural and social systems have been modeled using signals on simplexes of dimension greater than one \cite{sizemore2018cliques,iacopini2019simplicial}. In the context of simplicial complexes, edge and higher-order flows have also been formalized mathematically using higher-order random walks and Laplacian operators \cite{schaub2020random}.

A fundamental question in complex systems science, concerns the emergence of collective behavior such as synchronization of topological signals \cite{carletti2023global,wang2024global,ghorbanchian2021higher,li2023synchronization}. In classical network synchronization theory, global synchronization of node dynamics is well understood through the Master Stability Function (MSF) formalism \cite{pecora1998master,barahona2002synchronization}. Extending this framework to higher-order structures requires incorporating spectral properties of Hodge-Laplacian operators, which naturally encode incident relations between simplexes. In recent work~\cite{carletti2023global}, authors have developed a general MSF theory for topological signals coupled through the Hodge-Laplacian operator. They provided conditions for
the existence and stability of the synchronous manifold for topological signals of a given dimension, $k$, when interactions are governed by the $k$-Hodge-Laplacian operator.

In the present work, we generalize this framework by introducing a new class of dynamical models in which interactions between simplexes of the same $k$-dimension occur through two independent channels with different strengths. Specifically, coupling is mediated separately by the down and up Hodge-Laplacian operators, which encode interactions through $(k-1)$- and $(k+1)$-dimensional simplexes, respectively. This decomposition introduces two independent coupling weights, allowing us to systematically investigate the stability
of global synchronization in a two-parameter space. By exploiting the simultaneous diagonalizability of the down and up Hodge-Laplacian matrices, we derive a MSF for the two-channels coupling model. Linearization around the synchronous manifold reveals three classes of perturbations: neutral modes within the harmonic subspace and two distinct transverse mode families associated with the spectra of the down and up Hodge-Laplacian matrices. The resulting stability conditions generalize classical MSF theory to higher-order topological
signals with multi-channel interactions.

To corroborate the theory, we develop in full detail the study of Stuart-Landau oscillators~\cite{selivanov2012adaptive,Nakao20142411,DIPATTI2018447,SegnouMDNC2026}, with odd coupling functions defined on nodes, links, and triangles of representative simplicial and cell complexes. We determine the analytical conditions for the emergence of synchronization as well as for the absence of the latter. Numerical simulations reveal that the interplay between the two coupling channels leads to a rich set of dynamical regimes, including desynchronized and synchronized states. 

The work is organized as follows. In Sec. \ref{sec:HODyn}, we introduce the general framework for higher-order dynamical systems defined on simplicial and cell complexes, and we present the governing equations for topological signals coupled through down and up Hodge-Laplacian operators. We also derive the conditions for the existence of the synchronous manifold and perform the linear stability analysis leading to a generalized MSF formulation. In Sec. \ref{sec:SLtopo}, we apply the developed theory to the case of topological Stuart–Landau oscillators on a simplicial complex and analytically characterize the stable synchronization regions in terms of the coupling parameters. These theoretical predictions are further validated through extensive numerical simulations, highlighting the interplay between the two coupling channels. Finally, in Sec. \ref{sec:conc}, we summarize our main findings and discuss their implications for synchronization phenomena in higher-order networked systems. 
\section{Higher-order dynamics on simplicial and cell complexes}
\label{sec:HODyn}
\begin{figure}[!ht]
	\centering
	\includegraphics[width=1.0\linewidth]{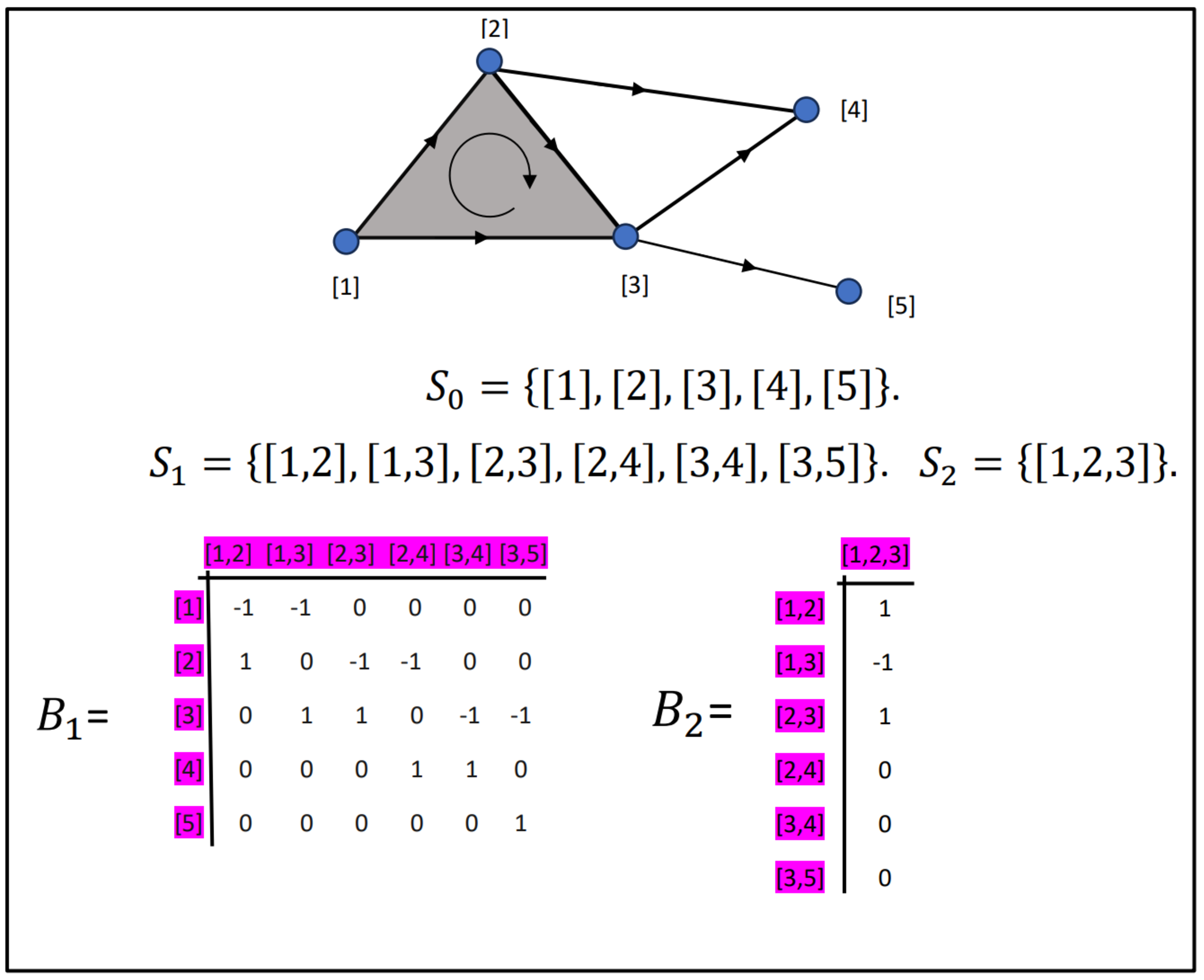}
	\caption{\textbf{Example of oriented $2$-simplicial complex and its incidence matrices.}
		Schematic representation of an oriented two-dimensional simplicial complex composed of the node set $S_0$ with $5$ nodes (blue circles, nodes do not have any orientation), the edge set $S_1$ with $6$ oriented edges (black arrows, directions of the arrows represent their orientations), and the triangle set $S_2$ with one oriented triangle (gray-filled triangle). The direction of the curved arrow inside the triangle indicates its orientation. The corresponding incidence matrices $\mathbf{B}_1$ and $\mathbf{B}_2$ are shown below the schematic representation. The nodes, edges, and triangle are ordered and labeled in magenta along the top and left sides of the respective matrices. For $\mathbf{B}_2$, the $(i,j)$-th entry is $+1$ if the orientation of the $i$-th edge is compatible (directions of their arrows are the same) with the orientation induced by the $j$-th triangle, $-1$ if the two orientations are opposite, and $0$ if the $i$-th edge is not a face of the $j$-th triangle. For $\mathbf{B}_1$, the $(i,j)$-th entry is $+1$ if the $i$-th node is the head of the $j$-th oriented edge, $-1$ if it is the tail, and $0$ if the node is not incident to that edge.}
	\label{Sd_simplicial}
\end{figure}

Higher-order networks are naturally represented by topological structures that generalize ordinary graphs. In this work, we consider both simplicial and cell complexes, which provide a unified framework for describing interactions among groups of arbitrary but finite size.
\\Let $k$ be a non-negative integer; then a $k$-simplex is the convex hull of (affinely independent) $(k+1)$ points, also called vertices or nodes, and is denoted by
\[
\sigma^k=[v_0,v_1,\ldots,v_k].
\]
A face of $\sigma^k$ is the set of $k$-vertices obtained by removing one vertex from $\sigma^k$; the face will thus be a $k$-simplex; for instance, $\sigma^{k-1}=[v_1,\ldots,v_k]\subset \sigma^k$ is a face of $\sigma^k$ where the first vertex has been removed. A simplex can be oriented, for instance, by fixing the order of its vertices, i.e., the node labels. Any simplex can have two orientations differing by the sign of the permutation of its nodes,
\[
[v_0,v_1,\ldots,v_k]=(-1)^{\tau(\pi)}[v_{\pi(0)},v_{\pi(1)},\ldots,v_{\pi(k)}]\, ,
\]
where $\pi$ is an arbitrary permutation of the $(k+1)$ vertices and $\tau(\pi)$ the parity of the permutation. 
A $D$-dimensional oriented simplicial complex $\mathcal{K}$ is a finite collection of simplices of dimension at most $D$ satisfying two properties: (i) every face of a simplex belonging to $\mathcal{K}$ also belongs to $\mathcal{K}$, and (ii) every simplex is assigned an orientation.\\
We denote by
\[
\mathcal{S}_k=\{\sigma_1^k,\sigma_2^k,\ldots,\sigma_{N_k}^k\}
\]
the set of all oriented $k$-simplices, where $N_k$ is their number. For example, in a $3$-simplicial complex, $\sigma^0$, $\sigma^1$, $\sigma^2$, and $\sigma^3$ correspond respectively to vertices, oriented edges, oriented triangles, and oriented tetrahedra.\\
More generally, a $D$-dimensional oriented cell complex $\mathcal{X}$ is a finite collection of oriented cells of dimension at most $D$, attached together through their boundaries~\cite{hoppe2025}. Unlike simplicial complexes, built with simplices, cell complexes may contain more
general geometric objects, which are referred to as cells. A
$0$-cell is a point, a $1$-cell is an object homeomorphic to a
$1$-simplex, a $2$-cell is an object homeomorphic to a $2$-disk and may be represented
by a filled polygon. Similarly, a
$3$-cell is an object homeomorphic to a filled $2$-sphere, i.e., a ball, and may be represented
by a polyhedron. This construction extends
analogously to cells of higher dimensions. We denote by
\[
\mathcal{E}_k=\{e_1^k,e_2^k,\ldots,e_{M_k}^k\}
\]
the set of oriented $k$-cells, where $M_k$ is the number of $k$-cells. Since both simplicial and cell complexes possess well-defined boundary relations, all constructions presented below apply equally to either setting. For simplicity, we denote by $\mathcal{C}$ either an oriented simplicial complex or an oriented cell complex and by $c_i^k$ its oriented $k$-dimensional element.\\
For each dimension $k$, the associated $k$-chain group is the free abelian group generated by the oriented $k$-cells,
\[
C_k(\mathcal{C})
=
\left\{
\sum_i a_i c_i^k
\;\middle|\;
a_i\in\mathbb{Z},
\;
c_i^k\in\mathcal{C}
\right\}.
\]
Each element of $C_k(\mathcal{C})$ is called a $k$-chain and represents a formal integer linear combination of oriented $k$-cells. If we extend the coefficients from $\mathbb{Z}$ to $\mathbb{R}$, and identify
\[
C_k(\mathcal{C};\mathbb{R})
=
\operatorname{span}_{\mathbb{R}}
\{c_1^k,c_2^k,\ldots,c_{N_k}^k\},
\] then it forms an $N_k$-dimensional vector space over the field of real numbers.
\\The vector space of all linear mappings or homomorphisms from the vector space $C_k(\mathcal{C};\mathbb{R})$ to the $d$-dimensional Euclidean space $\mathbb{R}^d$ is called the $k$-cochain space, and it is denoted as \[
C^k(\mathcal{C};\mathbb{R})
=
\operatorname{Hom}
\left(
C_k(\mathcal{C};\mathbb{R}),
\mathbb{R}^d
\right).
\]
Thus, a $k$ cochain $\Phi_k\in C^k(\mathcal{C};\mathbb{R})$ is a linear mapping and can be represented as a the vector
\[
\Phi_k
=
\begin{bmatrix}
	\Phi_k(c_1^k)\\
	\Phi_k(c_2^k)\\
	\vdots\\
	\Phi_k(c_{N_k}^k)
\end{bmatrix}
\in
\mathbb{R}^{dN_k}.
\]
For the sake of pedagogy, we hereby present an application with $d=2$; these cochains represent topological signals defined on the complex plane $\mathbb{C} \cong \mathbb{R}^2$, however the theory is general and applies beyond the studied example. The entries of $\Phi_k$ correspond to the dynamical variables associated with simplices (or cells) of the same dimension; in particular, $0$-cochains represent complex node signals, $1$-cochains represent complex edge signals, and $2$-cochains represent complex triangle (or face) signals.
\\The topology of the simplicial or cell complex is encoded through the boundary operators,
\[
\partial_k:
C_k(\mathcal{C})
\longrightarrow
C_{k-1}(\mathcal{C}),
\]
which map each oriented $k$-cell to the oriented sum of its $(k-1)$-dimensional boundary cells. For an oriented $k$-simplex $\sigma=[v_0,v_1,\ldots,v_k]$
the boundary operator is defined by
\[
\partial_k\sigma^k
=
\sum_{i=0}^{k}
(-1)^i
[v_0,\ldots,\widehat{v}_i,\ldots,v_k],
\]
where $\widehat{v}_i$ denotes omission of the vertex $v_i$. For a cell complex, the boundary operator is defined analogously by summing all oriented boundary $(k-1)$-cells with the orientations induced by the parent $k$-cell. With respect to the canonical bases of the chain groups, the boundary operator is represented by the boundary (or incidence) matrix $\mathbf{B}_k \in
\mathbb{Z}^{N_{k-1}\times N_k}$,
whose entries are given by
\begin{equation}
	\label{eq:Bk}
	B_k(i,j)=
	\begin{cases}
		1 & \text{ if }c_i^{k-1}\sim c_j^{k}\\
		-1 & \text{ if }c_i^{k-1}\not\sim c_j^{k}\\
		0 & \text{ otherwise}\, ,
	\end{cases}
\end{equation}
where we denoted with $c_i^{k-1}\sim c_j^{k}$ the fact that $c_i^{k-1}$ is a face of $c_j^{k}$ with a coherent orientation, while $\not\sim$ denotes incoherent orientation. The interested reader can find a simple example of an oriented $2$-simplicial complex with the matrices $\mathbf{B}_1$ and
$\mathbf{B}_2$ in Fig.~\ref{Sd_simplicial}.
\\
A fundamental property of simplicial and cell complexes is that the boundary of a boundary is always empty. Algebraically, this property is expressed as
\begin{equation}
	\label{eq:partkkp1}
	\partial_k\partial_{k+1}=0\, .
\end{equation}
Indeed, consider a $(k+1)$-cell. Its boundary consists of oriented $k$-faces. Applying the boundary operator once more generates all $(k-1)$-faces. However, every $(k-1)$-face belongs to exactly two adjacent $k$-faces with opposite induced orientations, so that each contribution appears twice with opposite signs and therefore cancels. Hence condition~\eqref{eq:partkkp1} holds true. Representing the boundary operators in matrix form immediately yields the fundamental identity,
\begin{equation}
	\mathbf{B}_k\mathbf{B}_{k+1}=0\, ,
	\label{eq:boundary_boundary_zero}
\end{equation}
which is the algebraic expression of the topological principle that ``the boundary of a boundary is zero''. This identity underlies the construction of the Hodge-Laplacian operators used throughout this work.\\
In the example shown in
Fig.~\ref{Sd_simplicial}, the validity of this identity can be verified directly
from the incidence matrices $\mathbf{B}_1$ and $\mathbf{B}_2$.
Indeed, the oriented boundary edges of the triangle have a boundary
consisting of vertices that cancel pairwise because each vertex occurs
with opposite signs, e.g., $\partial_2 [1,2,3]=[2,3]-[1,3]+[1,2]$, hence
\begin{widetext}\[\partial_1\partial_2 [1,2,3]=\partial_1[2,3]-\partial_1[1,3]+\partial_1[1,2]=[2]-[3]-[1]+[3]+[1]-[2]=0\, .\]
\end{widetext}
We can now introduce the $k$-th Hodge-Laplacian given by
\begin{equation}
	\label{eq:Lkupdown}
	\mathbf{L}_k=\mathbf{L}_k^{\mathrm{down}}+\mathbf{L}_k^{\mathrm{up}}
	:=\mathbf{B}_k^{\top}\mathbf{B}_k+\mathbf{B}_{k+1}\mathbf{B}_{k+1}^{\top}\, .    
\end{equation}
Since both $\mathbf{L}_k^{\mathrm{down}}$ and $\mathbf{L}_k^{\mathrm{up}}$ are positive
semidefinite, a vector belongs to the kernel of $\mathbf{L}_k$ if and only if it
belongs simultaneously to the kernels of $\mathbf{B}_k$ and $\mathbf{B}_{k+1}^{\top}$.
Thus, the harmonic subspace is
\[
\ker(\mathbf{L}_k)
=
\ker(\mathbf{B}_k)\cap\ker(\mathbf{B}_{k+1}^{\top}).
\]
The dimension of this harmonic subspace is the $k$-th Betti number
\begin{equation}
	\label{eq:bettik}
	\beta_k=\dim(\ker(\mathbf{L}_k))\, .
\end{equation}
Equivalently, $\beta_k$ is the multiplicity of the zero eigenvalue of the
$k$-th Hodge-Laplacian and thus if the eigenvalues of $\mathbf{L}_k$ are ordered as
\begin{equation}
	\label{eq:eigenvalues}
	0=\lambda_1=\cdots=\lambda_{\beta_k}
	<
	\lambda_{\beta_k+1}
	\leq\cdots\leq
	\lambda_{N_k}\, ,    
\end{equation}
then the first $\beta_k$ eigenvectors span the harmonic subspace, while
the remaining eigenvectors correspond to the non-harmonic modes. Consequently, the number of nonzero eigenvalues of $\mathbf{L}_k$ is
$N_k-\beta_k$. We will see in the following that this property will play a relevant role in the synchronization problem.

Let us consider a $D$-dimensional simplicial complex (or cell complex), whose $k$-simplices (or $k$-cells), $0\leq k \leq D$, have been oriented and the whole structure be encoded into the boundary matrices $\mathbf{B}_k$ given by~\eqref{eq:Bk}. Let us fix $k\in \{0,\dots, D\}$ and consider $\mathbf{X}_k$ to be a topological signal, i.e., a cochain defined on the $k-$simplices (or $k-$cells) of the simplicial complex (or cell complex). We can assign, for all $i=1,\dots, N_k$, $d$-dimensional variables, $x_i \in\mathbb{R}^d$, to each $k-$simplex (or $k-$cell) $i$~\footnote{Because in the following we will be interested in the dynamics of $k$-simplices (or $k$-cells) for a fixed $k$, to lighten the notations we decided to denote by $x_i$ the $d$-dimensional $k$-simplex (or $k$-cell) instead of the more complete notation $x_i^{(k)}$.}, hence $\mathbf{X}_k=(x_1^\top,\dots,x_{N_k}^\top)^\top\in \mathbb{R}^{dN_k}$. The evolution of topological signal on each isolated simplex (or cell) is given 
\begin{equation}
	\label{eq:odeisol}\frac{d\mathbf{X}_k}{dt}=f(\mathbf{X}_k)\, ,
\end{equation}
where the function $f$ acts component-wise, i.e., $f(\mathbf{X}_k)=(f(x_1)^\top,\dots,f(x_{N_k})^\top)^\top$. Moreover to respect the invariance of the dynamics by change of orientation of $k$-simplices (or $k$-cells), the function $f$ should be odd.

\par The dynamics of the topological signals for the whole simplicial complex (or cell complex) can be described by
\begin{equation}
	\label{eq:f}
	\begin{split}
		\frac{d\mathbf{X}_k}{dt} = f(\mathbf{X}_k) - \mu^{\text{down}} (\mathbf{L}_k^{\text{down}}\otimes \mathbf{I}_d) g_{\text{down}}(\mathbf{X}_k) \\- \mu^{\text{up}}(\mathbf{L}_k^{\text{up}}\otimes \mathbf{I}_d) g_{\text{up}}(\mathbf{X}_k)\,,  
	\end{split}
\end{equation}
where $\mathbf{I}_d$ is the $d$-dimensional identity matrix, and $\mathbf{L}_k^{\text{down}}$, resp. $\mathbf{L}_k^{\text{up}}$, is the down, resp. up, Hodge-Laplacian operator associated to the simplicial complex (or cell complex), given by~\eqref{eq:Lkupdown}. The functions $g_{\text{down}}$, $g_{\text{up}}$ represent the coupling and also act component-wise; $\mu^{\text{down}}$ and $\mu^{\text{up}}$ are the coupling strengths, which in general are complex numbers. Let us recall that also the functions $g_{\text{down}}$ and $g_{\text{up}}$ should be odd to preserve the invariance of the dynamics with respect to the orientation of the simplexes~\cite{carletti2023global}.


We are interested in studying global synchronization of topological signals~\cite{carletti2023global,wang2024global} 
whose evolution is described by Eq.~\eqref{eq:f}. A necessary condition for the existence of the synchronous manifold, is the fact that the homogeneous vector $\bf{U} =(U_1,\dots,U_{N_k})^\top\in \mathbb{R}^{N_k}$, with $U_i = \pm 1$ if $k\geq 1$ and $U_i=1$ if $k=0$, belongs to the kernel of the Hodge Laplace operator~\footnote{Let us however observe that if condition~\eqref{eq:condLkU0} holds true, then one can always reorient the $k$-simplexes associated to the negative components of ${\bf U}$ to eventually deal with the vector ${\bf u}=(1,...,1)^\top$ also for $k\geq 1$.}, namely
\begin{equation}
	\label{eq:condLkU0}
	\mathbf{L}_k \bf{U} = 0\, ,
\end{equation}
so $\bf{U}$ belongs to the harmonic subspace of the $k$-dimensional topological signal space.
The latter relation is equivalent to
\begin{equation}
	\mathbf{B}_k \bf{U} = 0\text{ and } \mathbf{B}_{k+1}^\top \bf{U} = 0\, .
\end{equation}
Physically, the latter means that the coupling terms generated by both the down and up Hodge-Laplacians vanish on $\bf{U}$. Therefore, when the system lies in the homogeneous state $\mathbf{X}_k(t) = \bf{U} \otimes \mathbf{s}(t)$, where $\otimes$ denotes the Kronecker product and $\mathbf s(t)\in \mathbb{R}^d$ is a solution of Eq.~\eqref{eq:odeisol}, neither coupling channel produces a coupling force, and every $k$-simplex can evolve according to the same isolated dynamics 
\begin{eqnarray}
	\label{eq:st}
	\frac{d\mathbf{s}}{dt} = f(\mathbf{s})\, .
\end{eqnarray}
Hence, the synchronous manifold is given by
\begin{equation}
	\mathcal{S} = \left\{ \mathbf{X}_k(t) = \bf{U} \otimes \mathbf{s}(t) \right\}\, .
\end{equation}


To study the stability of the synchronous solution, let us consider a perturbation about the latter
\begin{align}
	\label{eq:xi}
	\mathbf{X}_k(t) &= \bf{U} \otimes \mathbf{s}(t) + \mathbf{\xi}(t)\, .
\end{align}
where $\mathbf{\xi}(t)$ is assumed to be small. By inserting the latter ansatz into Eq.~\eqref{eq:f}, and retaining only the linear terms, we obtain the variational equations
\begin{widetext}
	\begin{eqnarray}
		\label{eq:dxi}
		\frac{d\mathbf{\xi}}{dt}&=& \left[\mathbf{I}_{N_k} \otimes \mathbf{J}_f(\mathbf{s})] \mathbf{\xi} 
		- \mu^{\text{down}} (\mathbf{L}_k^{\text{down}} \otimes \mathbf{J}_{g_{\text{down}}}(\mathbf{s})) \mathbf{\xi} - \mu^{\text{up}} (\mathbf{L}_k^{\text{up}} \otimes \mathbf{J}_{g_{\text{up}}}(\mathbf{s})) \mathbf{\xi}\right]\, ,
	\end{eqnarray}
\end{widetext}

where $\mathbf{J}_f(\mathbf{s})$ is the Jacobian of $f$ evaluated on the solution $\mathbf{s}(t)$, similarly for $\mathbf{J}_{g_{\text{down}}}(\mathbf{s})$ and $\mathbf{J}_{g_{\text{up}}}(\mathbf{s})$.


Let us start by observing that the up and down Hodge-Laplacian operators~\eqref{eq:Lkupdown} do commute
\begin{align*}
	\mathbf{L}_k^{\mathrm{down}} \mathbf{L}_k^{\mathrm{up}} = 0 =
	\mathbf{L}_k^{\mathrm{up}} \mathbf{L}_k^{\mathrm{down}}\, ,
\end{align*}
therefore they share eigenvectors. Let us divide the eigenvectors of the Hodge-Laplacian matrix into three classes. Those of the class $0$ satisfying 
\begin{equation}
	\label{eq:class0}
	\mathbf{L}_k^{\text{up}}v_j^{(0)}=\mathbf{L}_k^{\text{down}}v_j^{(0)}=0\, ,
\end{equation}
namely in the kernels of the $k$-Hodge-Laplacian matrix. Those in the class I such that
\begin{equation}
	\label{eq:classI}
	\mathbf{L}_k^{\text{down}}v_j^{(\mathrm{I})}=\lambda_j v_j^{(\mathrm{I})}\text{ and } \mathbf{L}_k^{\text{up}}v_j^{(\mathrm{I})}=0\, ,
\end{equation}
where $\lambda_j>0$. And finally those in the class II:
\begin{equation}
	\label{eq:classII}
	\mathbf{L}_k^{\text{up}}v_j^{(\mathrm{II})}=\lambda_j v_j^{(\mathrm{II})}\text{ and } \mathbf{L}_k^{\text{down}}v_j^{(\mathrm{II})}=0\, ,
\end{equation}
where once again $\lambda_j>0$.
\begin{figure}[!ht]
	\centering
	\includegraphics[width=1.0\linewidth]{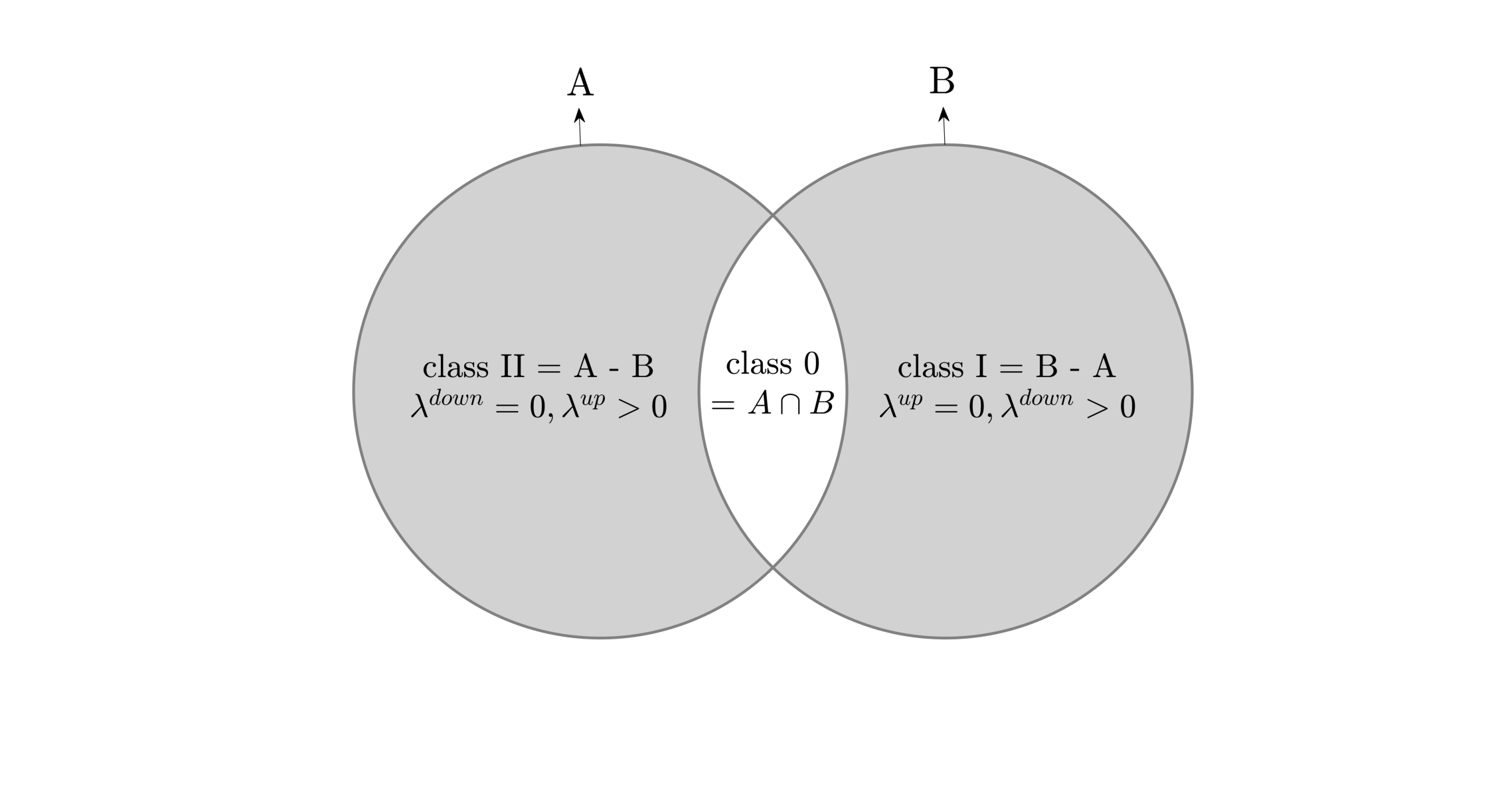}
	\caption{{\bf The Hodge-Laplace decomposition for the spectrum of $\mathbf{L}_k$}. The two sets, A and B, represented by the two circles, contain the eigenvectors of $\mathbf{L}_k^{\mathrm{down}}$, resp. of $\mathbf{L}_k^{\mathrm{down}}$, such that $\mathbf{L}_k^{\mathrm{down}}v_i=0$, resp. $\mathbf{L}_k^{\mathrm{up}}v_i=0$. The full set of common eigenvectors is the union $A\cup B=\{v_i|\,i=1,2,\dots,v_{N_k}\}$, and the intersection $A\cap B=\{v_i|\mathbf{L}_kv_i=0\}$ is the set of class 0 eigenvectors, i.e., the harmonic eigenvectors. The other two classes are two substractions A-B (class II) and B-A (class I). Class 0 corresponds to the harmonic modes, i.e., the eigenvectors in
		$\ker(\mathbf{L}_k)$. Class I consists of the eigenvectors associated exclusively with $\mathbf{L}_k^{\mathrm{down}}$, whereas Class II consists of the eigenvectors associated exclusively with $\mathbf{L}_k^{\mathrm{up}}$. These three classes provide the spectral decomposition underlying the generalized master stability framework.}
	\label{fig1}
\end{figure}
These three disjoint classes of eigenvectors form a partition of the eigenbasis of the $k$-th Hodge-Laplacian matrix $\mathbf{L}_k$ (see the Venn diagram in  Fig. \ref{fig1}), and determine thus the Hodge decomposition.

We can now use the eigenbasis of the Hodge-Laplacian operator to rewrite the perturbation $\mathbf{\xi}$ as
\begin{equation}
	\mathbf{\xi} = \sum_{j=1}^{N_k} \mathbf{v}_j \otimes \mathbf{\zeta}_j(t)\, ,
\end{equation}
hence by using the orthonormality property of the eigenvectors, Eq.~\eqref{eq:dxi} becomes
\begin{equation}
	\label{class1_var}
	\frac{d\mathbf{\zeta}_j}{dt} = \left[ \mathbf{J}_{f}(\mathbf{s}) - \mu^{\text{down}} \lambda_j \mathbf{J}_{g_{\text{down}}}(\mathbf{s}) \right] \mathbf{\zeta}_j\, ,
\end{equation}
for indexes $j$ associated to eigenvectors of class I, and
\begin{equation}
	\label{class2_var}
	\frac{d\mathbf{\zeta}_j}{dt} = \left[ \mathbf{J}_{f}(\mathbf{s})  - \mu^{\text{up}} \lambda_j \mathbf{J}_{g_{\text{up}}}(\mathbf{s}) \right] \mathbf{\zeta}_j\,
\end{equation}
in the case of class II. Finally, in the case of eigenvectors in the kernel of the Hodge-Laplacian matrix, i.e., of class $0$, we get,
\begin{equation}
	\label{class0_var}
	\frac{d\mathbf{\zeta}_j}{dt} =  \mathbf{J}_{f}(\mathbf{s})  \mathbf{\zeta}_j\, .
\end{equation}

The latter three equations~\eqref{class1_var},~\eqref{class2_var} and~\eqref{class0_var} can be cast in a compact form by introducing the matrix
\begin{widetext}
	\begin{equation}
		\label{eq:Matrix}
		\frac{d}{dt}
		\begin{bmatrix}
			\mathbf{\zeta}^{(0)}_j \\
			\mathbf{\zeta}^{(\mathrm{I})}_j \\
			\mathbf{\zeta}^{(\mathrm{II})}_j
		\end{bmatrix}
		=
		\begin{bmatrix}
			\mathbf{J}_{f}(\mathbf{s}) & 0 & 0 \\
			0& \mathbf{J}_{f}(\mathbf{s}) -\mu^{\text{down}} \lambda_j \mathbf{J}_{g_{\text{down}}}(\mathbf{s})& 0\\
			0 & 0 & \mathbf{J}_{f}(\mathbf{s}) - \mu^{\text{up}}\lambda_j \mathbf{J}_{g_{\text{up}}}(\mathbf{s})
		\end{bmatrix}
		\begin{bmatrix}
			\mathbf{\zeta}^{(0)}_j \\
			\mathbf{\zeta}^{(\mathrm{I})}_j \\
			\mathbf{\zeta}^{(\mathrm{II})}_j
		\end{bmatrix}\, ,
	\end{equation} 
\end{widetext}   
where we have introduced $\mathbf{\zeta}^{(0)}_j$, $\mathbf{\zeta}^{(\mathrm{I})}_j$ and $\mathbf{\zeta}^{(\mathrm{II})}_j$ to denote the projection of $\mathbf{\xi}$ onto eigenvectors in class 0, in class I, and in class II.

Let us eventually define $\Lambda(\lambda_j)$ to be the maximum Lyapunov exponent of the linear system~\eqref{eq:Matrix}, considered as a function of the eigenvalues of the Hodge-Laplacian matrix, $\lambda_j$. This function allows to determine the stability of the synchronous state $\mathcal{S}$, indeed the latter is stable if for all transverse modes $j > {{\beta}_k}$
\begin{equation}
	\Lambda(\lambda_j) < 0\, ,
\end{equation} 
where ${\beta}_k$ is the $k$-th Betti number~\eqref{eq:bettik}. The Hodge decomposition plays a central role in determining the stability of
the synchronized state. Indeed, as already stated in ~\eqref{eq:eigenvalues}, there are $N_k-\beta_k$ non-zero eigenvalues of the $k$-th Hodge-Laplacian and the associated harmonic modes correspond to perturbations that vanish because of the action of the down or up Hodge-Laplacian coupling. The resulting linearized equation, Eq.~\eqref{class0_var}, is the one associated to the isolated system~\eqref{eq:odeisol}. The stability
conditions for the non-harmonic modes can therefore be expressed in terms
of the nonzero eigenvalues, while the $\beta_k$ harmonic modes are treated
separately. This leads to the stability conditions, that the synchronous state $\mathcal{S}$ is stable if 
\begin{equation}
	\Lambda_{\max}:=\max_{{\beta}_k< r \leq N_k}\{\Lambda(\lambda_r)\}<0\, .
\end{equation}
Let us observe that by replacing $\lambda_j$ in Eq.~\eqref{eq:Matrix} with a continuous positive variable, say $x$, one can similarly define the MSF, to be the maximum Lyapunov exponent of system~\eqref{eq:Matrix}  considered as a function of $x$, $\mathrm{MSF}(x)$. Because $\Lambda(\lambda_j)=\mathrm{MSF}(\lambda_j)$, with a small abuse of language, in the following we will call both functions MSF.

\section{Application to topological Stuart-Landau oscillators}
\label{sec:SLtopo}

Having characterized the synchronization properties of general topological signals, we now present an application of the above theory to Stuart-Landau oscillators defined on top of $k$-simplexes of a given $D$-simplicial complex, and coupled as in Eq.~\eqref{eq:f}. Our goal will be to determine the condition for the emergence of global topological synchronization as a function of the coupling parameters $\mu^{\text{down}}$ and $\mu^{\text{up}}$.

Let us thus consider a $D$-dimensional simplicial complex, whose $k$-simplexes, $0\leq k \leq D$, have been oriented and the incidence matrices $\mathbf{B}_k$ have been computed~\eqref{eq:Bk}. Let us fix $k\in \{0,\dots, D\}$ and consider the evolution of the $k$-topological Stuart-Landau signal, $w_\ell\in\mathbb{C}$, $\ell=1,\dots,N_k$,  i.e., a cochain defined on the $k-$simplexes of the simplicial complex~\footnote{Let us observe the we here use the lighter notation $w_\ell$, instead of the more explicit one, $w^{(k)}_\ell$, because the dimension of the complex is fixed to a given $k$.}. The dynamics of the topological signal is then given
\begin{widetext}
	\begin{equation}
		\label{eq:x1dot}
		\frac{d{w}_\ell}{dt} = \sigma w_\ell-\beta w_\ell |w_\ell|^2- \mu^{\text{down}} \sum_{j} L_k^{\text{down}}(\ell,j) \, g_{\text{down}}(w_j)-\mu^{\text{up}} \sum_{j} L_k^{\text{up}}(\ell,j) \, g_{\text{up}}(w_j)\, ,
	\end{equation}
	where $\sigma$ and $\beta$ are complex model parameters and $\mu^{\text{down}}$ and $\mu^{\text{up}}$ complex coupling parameters. The Hodge-Laplacian matrices are defined by Eq.~\eqref{eq:Lkupdown} and the coupling functions are given by~\cite{carlettifanelli2022}
	\begin{equation}
		g_{\text{down}}(x) = x |x|^{m_{\text{down}}-1}\text{ and }g_{\text{up}}(x) = x |x|^{m_{\text{up}}-1}\, ,
	\end{equation}  
\end{widetext}

for some integers $m_{\text{down}}$ and $m_{\text{up}}$. This choice of the coupling function provides a simple nonlinear
generalization of linear coupling while preserving the oddness condition
required for invariance under reversal of simplex orientation and the rotation invariance of the Stuart-Landau model; the latter will simplify the following analysis.

Let us assume the oriented simplicial complex to satisfy the following conditions
\begin{equation}
	\label{eq:BBpu}
	\mathbf{B}_k\mathbf{u}=0\text{ and }\mathbf{B}_{k+1}^\top\mathbf{u}=0\, ,
\end{equation}
where $\mathbf{u}=(1,\dots,1)^\top$. Then one can prove that if $\sigma_{\Re}>0$ and $\beta_{\Re}>0$, Eq.~\eqref{eq:x1dot} admits the following homogeneous limit-cycle solution
\begin{equation}
	w_\ell(t) = {s}(t) 
	= \sqrt{\frac{\sigma_{\Re}}{\beta_{\Re}}} 
	e^{i\omega t}\,, ~~ \ell=1,\dots,N_k\, ,
\end{equation}
where the frequency of the limit cycle is given by $\omega = \sigma_{\Im} - \beta_{\Im}\frac{\sigma_{\Re}}{\beta_{\Re}}$. 

To study the stability of this homogeneous solution, i.e., the synchronous manifold, $w_{\ell}(t)=s(t)$, for all $\ell=1,\dots,N_k$, we perform a linear stability analysis by slightly perturbing the latter and then determine the time evolution of the added perturbations. More precisely we consider
\begin{equation}
	\label{eq:pert}
	w_{\ell}(t)=s(t)(1+\rho_\ell)e^{i\theta_\ell}\, , 
\end{equation}
where $\rho_\ell$ and  $\theta_\ell$ are real functions. By injecting the latter ansatz into~Eq.~\eqref{eq:x1dot} and retaining only first order terms in the small quantities we obtain 
\begin{widetext}
	\begin{eqnarray}
		\label{eq:linearization}
		\frac{d}{dt}\left(\begin{matrix}
			\rho_\ell\\\theta_\ell
		\end{matrix}\right)=\left(\begin{matrix}
			-2\sigma_{\Re} & 0 \\
			-2\beta_{\Im}\frac{\sigma_{\Re}}{\beta_{\Re}} & 0
		\end{matrix}\right)\left(\begin{matrix}
			\rho_\ell\\\theta_\ell
		\end{matrix}\right)- |s|^{m_{\text{down}}-1}\sum_jL_k^{\text{down}}(\ell,j)\left(\begin{matrix}
			m_{\text{down}}\mu^{\text{down}}_{\Re} &-\mu^{\text{down}}_{\Im} \\ m_{\text{down}} \mu^{\text{down}}_{\Im} & \mu^{\text{down}}_{\Re} 
		\end{matrix}\right) \left(
		\begin{matrix}
			\rho_j\\\theta_j
		\end{matrix}
		\right)\\-|s|^{m_{\text{up}}-1}\sum_jL_k^{\text{up}}(\ell,j)\left(\begin{matrix}
			m_{\text{up}}\mu^{\text{up}}_{\Re} & -\mu^{\text{up}}_{\Im} \\ m_{\text{up}} \mu^{\text{up}}_{\Im} & \mu^{\text{up}}_{\Re} 
		\end{matrix}\right) \left(
		\begin{matrix}
			\rho_j\\\theta_j
		\end{matrix}
		\right)\notag\, .
	\end{eqnarray}
\end{widetext}
Let us consider again the division of the eigenvectors of the Hodge-Laplacian matrices into three classes; we can then project $\rho_j$ and $\theta_j$ onto the eigenvectors
\begin{equation}
	\label{eq:proj}
	\begin{split}
		\left(
		\begin{matrix}
			\rho_j\\
			\theta_j
		\end{matrix}
		\right)=\sum_r
		\left(
		\begin{matrix}
			\hat{\rho}^{(0)}_r\\
			\hat{\theta}^{(0)}_r
		\end{matrix}
		\right) (v^{(0)}_r)^j+\sum_r
		\left(
		\begin{matrix}
			\hat{\rho}^{(\mathrm{I})}_r\\
			\hat{\theta}^{(\mathrm{I})}_r
		\end{matrix}
		\right) (v^{(\mathrm{I})}_r)^j\\+\sum_r
		\left(
		\begin{matrix}
			\hat{\rho}^{(\mathrm{II})}_r\\
			\hat{\theta}^{(\mathrm{II})}_r
		\end{matrix}
		\right) (v^{(\mathrm{II})}_r)^j\, .
	\end{split}
\end{equation}

By inserting the latter into Eq.~\eqref{eq:linearization} we obtain for the class 0
\begin{equation}
	\label{eq:proj0}
	\frac{d}{dt}\left(
	\begin{matrix}
		\hat{\rho}^{(0)}_r\\
		\hat{\theta}^{(0)}_r
	\end{matrix}
	\right) =\left(\begin{matrix}
		-2\sigma_{\Re} & 0 \\
		-2\beta_{\Im}\frac{\sigma_{\Re}}{\beta_{\Re}} & 0
	\end{matrix}\right)\left(
	\begin{matrix}
		\hat{\rho}^{(0)}_r\\
		\hat{\theta}^{(0)}_r
	\end{matrix}
	\right)\, ,
\end{equation}
then for the class I
\begin{widetext}
	\begin{equation}
		\label{eq:projI}
		\frac{d}{dt}\left(
		\begin{matrix}
			\hat{\rho}^{(\mathrm{I})}_r\\
			\hat{\theta}^{(\mathrm{I})}_r
		\end{matrix}
		\right) =\left(\begin{matrix}
			-2\sigma_{\Re} & 0 \\
			-2\beta_{\Im}\frac{\sigma_{\Re}}{\beta_{\Re}} & 0
		\end{matrix}\right)\left(
		\begin{matrix}
			\hat{\rho}^{(\mathrm{I})}_r\\
			\hat{\theta}^{(\mathrm{I})}_r
		\end{matrix}
		\right)-|s|^{m_{\text{down}}-1}\lambda_r \left(\begin{matrix}
			m_{\text{down}}\mu^{\text{down}}_{\Re} & -\mu^{\text{down}}_{\Im} \\ m_{\text{down}} \mu^{\text{down}}_{\Im} & \mu^{\text{down}}_{\Re} 
		\end{matrix}\right) \left(
		\begin{matrix}
			\hat{\rho}^{(\mathrm{I})}_r\\
			\hat{\theta}^{(\mathrm{I})}_r
		\end{matrix}
		\right) \, ,
	\end{equation}  
\end{widetext}

and the class II
\begin{widetext}
	\begin{equation}
		\label{eq:projII}
		\frac{d}{dt}\left(
		\begin{matrix}
			\hat{\rho}^{(\mathrm{II})}_r\\
			\hat{\theta}^{(\mathrm{II})}_r
		\end{matrix}
		\right) =\left(\begin{matrix}
			-2\sigma_{\Re} & 0 \\
			-2\beta_{\Im}\frac{\sigma_{\Re}}{\beta_{\Re}} & 0
		\end{matrix}\right)\left(
		\begin{matrix}
			\hat{\rho}^{(\mathrm{II})}_r\\
			\hat{\theta}^{(\mathrm{II})}_r
		\end{matrix}
		\right)-|s|^{m_{\text{up}}-1}\lambda_r \left(\begin{matrix}
			m_{\text{up}}\mu^{\text{up}}_{\Re} & -\mu^{\text{up}}_{\Im} \\ m_{\text{up}} \mu^{\text{up}}_{\Im} & \mu^{\text{up}}_{\Re} 
		\end{matrix}\right) \left(
		\begin{matrix}
			\hat{\rho}^{(\mathrm{II})}_r\\
			\hat{\theta}^{(\mathrm{II})}_r
		\end{matrix}
		\right) \, .
	\end{equation}  
\end{widetext}
A sufficient condition for synchronization to arise is that the three linear systems~\eqref{eq:proj0},~\eqref{eq:projI} and~\eqref{eq:projII} are stable, i.e., with a spectrum with negative real part. Let us observe that the first system corresponds to the projection onto the synchronization manifold and thus it returns the same linear system one would obtain by using a single Stuart-Landau oscillator. It thus does not depend on the simplicial complex. We can straightforwardly conclude that its eigenvalues are $\Lambda_1^{(0)}=-2\sigma_\Re$ and $\Lambda_2^{(0)}=0$; the system~\eqref{eq:proj0} is hence marginally stable, because $\sigma_\Re>0$, but its peculiar shape allows to prove that it is indeed stable. To prove this claim let us first consider the evolution equation for $\hat{\rho}_r^{(0)}$; by direct inspection we can conclude that $\hat{\rho}_r^{(0)}(t)=\hat{\rho}_r^{(0)}(0)^{-2\sigma_{\Re}t}$, namely  $\hat{\rho}_r^{(0)}(t)\rightarrow 0$ for $t\rightarrow \infty$. By inserting this result in the equation for $\hat{\theta}_r^{(0)}$ we can conclude that the latter is a decreasing function converging thus to the constant value $\hat{\theta}_r^{(0)}(0)-\beta_{\Im}/\beta_{\Re}\hat{\rho}_r^{(0)}(0)$. Because we are dealing with class 0 and we are assuming~\eqref{eq:BBpu} to hold true, we can conclude that the unique index $r$, say $r=1$, in this class, is associated to the eigenvector $v_1^{(0)}=(1,\dots,1)^\top/\sqrt{N_k}$. This implies by Eq.~\eqref{eq:proj} that $\theta_j(t)=\hat{\theta}_1^{(0)}(t)v_1^{(0)}=\hat{\theta}_1^{(0)}(t)/\sqrt{N_k}$, hence
\begin{widetext}
	\begin{eqnarray*}
		\theta_j(t)\rightarrow \frac{1}{\sqrt{N_k}}\left(\hat{\theta}_1^{(0)}(0)-\frac{\beta_{\Im}}{\beta_{\Re}}\hat{\rho}_1^{(0)}(0)\right)&=&\frac{1}{\sqrt{N_k}}\sum_j \frac{1}{\sqrt{N_k}}\left({\theta}_j^{(0)}(0)-\frac{\beta_{\Im}}{\beta_{\Re}}{\rho}_r^{(0)}(0)\right)\\
		&=&\langle {\theta}_j^{(0)}(0) \rangle -\frac{\beta_{\Im}}{\beta_{\Re}} \langle {\rho}_r^{(0)}(0)\rangle =0\, ,
	\end{eqnarray*}  
\end{widetext}

where the first equality follows by the inverse change of variables~\eqref{eq:proj}, while the second one by the distribution of the initial condition with zero average.

Let us now consider the two remaining systems~\eqref{eq:projI} and~\eqref{eq:projII}, where the dependence on the simplicial complex is encoded via the eigenvalues $\lambda_r$. Being those matrices with constant coefficient for all $r$, we can hence compute their spectrum, namely to solve the two second degree equations, depending on $\lambda_r$:
\begin{widetext}
	\begin{align}
		\left(\Lambda^{(\mathrm{I})}\right)^2
		+\Lambda^{(\mathrm{I})}
		\Big[
		2\sigma_\Re
		+\mu^{\text{down}}_\Re
		(m_{\text{down}}+1)
		|s|^{m_{\text{down}}-1}\lambda_r
		\Big]+
		|s|^{m_{\text{down}}-1}\lambda_r
		\Big[
		2\sigma_\Re\mu^{\text{down}}_\Re+
		\nonumber\\
		+2\beta_\Im\frac{\sigma_\Re}{\beta_\Re}\mu^{\text{down}}_\Im
		+m_{\text{down}}
		|s|^{m_{\text{down}}-1}
		\lambda_r
		|\mu^{\text{down}}|^2
		\Big]
		=0
		\label{eq:Lambda2I}
	\end{align}  
\end{widetext}
and
\begin{widetext}
	\begin{align}
		\left(\Lambda^{(\mathrm{II})}\right)^2
		+\Lambda^{(\mathrm{II})}
		\Big[
		2\sigma_\Re
		+\mu^{\text{up}}_\Re
		(m_{\text{up}}+1)
		|s|^{m_{\text{up}}-1}\lambda_r
		\Big]+
		|s|^{m_{\text{up}}-1}\lambda_r
		\Big[
		2\sigma_\Re\mu^{\text{up}}_\Re
		+2\beta_\Im\frac{\sigma_\Re}{\beta_\Re}\mu^{\text{up}}_\Im+
		\nonumber\\
		+m_{\text{up}}
		|s|^{m_{\text{up}}-1}
		\lambda_r
		|\mu^{\text{up}}|^2
		\Big]
		=0.
		\label{eq:Lambda2II}
	\end{align}  
\end{widetext}   
Let us consider the explicit dependence of $\Lambda^{(\mathrm{I})}$ and $\Lambda^{(\mathrm{II})}$ on $\lambda_r$ and define $\Gamma^{(\mathrm{I})}(\lambda_r)$ and $\Gamma^{(\mathrm{II})}(\lambda_r)$ to be the root with the largest real part:
\begin{eqnarray}
	\label{eq:MSFI}
	\Gamma^{(\mathrm{I})}(\lambda_r)&=&\max \Big\{\Re\left[\Lambda_1^{(\mathrm{I})}(\lambda_r)\right],\Re\left[\Lambda_2^{(\mathrm{I})}(\lambda_r)\right]\Big\}\\
	\label{eq:MSFII}
	\Gamma^{(\mathrm{II})}(\lambda_r)&=&\max \Big\{\Re\left[\Lambda_1^{(\mathrm{II})}(\lambda_r)\right],\Re\left[\Lambda_2^{(\mathrm{II})}(\lambda_r)\right]\Big\}\, .
\end{eqnarray}
In conclusion we can define
\begin{equation}
	\label{eq:MSFSL}
	\Lambda_{max}:=\max\{\Gamma^{(\mathrm{I})}(\lambda_r),\Gamma^{(\mathrm{II})}(\lambda_r):\beta_k<r\leq N_k\}\,,
\end{equation}
where ${\beta}_k$ is the $k$-th Betti number of the Hodge-Laplacian matrix $\mathbf{L}_k$ of the considered simplicial complex. Let us now determine the conditions to have $\Lambda_{max}<0$ ensuring thus global synchronization.

One can prove that $\Gamma^{(\mathrm{I})}(0)=\Gamma^{(\mathrm{II})}(0)=0$ and moreover they have a ``parabola--like'' behavior once we consider their argument to be continuous variables, hence if their derivative at $0$ is negative, those functions will be always negative close to the origin. 

A straightforward computation returns

\begin{equation}
	\label{eq:derivMSF}
	\begin{split}
		\frac{d\Gamma^{(\mathrm{I})}}{d\lambda}(0)=-\left(\mu^{\text{down}}_\Re+\frac{\beta_\Im}{\beta_\Re}\mu^{\text{down}}_\Im\right)\text{ and }\\ \frac{d\Gamma^{(\mathrm{II})}}{d\lambda}(0)=-\left(\mu^{\text{up}}_\Re+\frac{\beta_\Im}{\beta_\Re}\mu^{\text{up}}_\Im\right)\, ,   
	\end{split}
\end{equation}

thus a necessary condition for synchronization is
\begin{equation}
	\label{eq:syncsuff}
	\mu^{\text{down}}_\Re+\frac{\beta_\Im}{\beta_\Re}\mu^{\text{down}}_\Im>0 \text{ and }\mu^{\text{up}}_\Re+\frac{\beta_\Im}{\beta_\Re}\mu^{\text{up}}_\Im>0\, ;
\end{equation}
\begin{figure*}[!ht]
	\centering
	\includegraphics[width=1.0\linewidth]{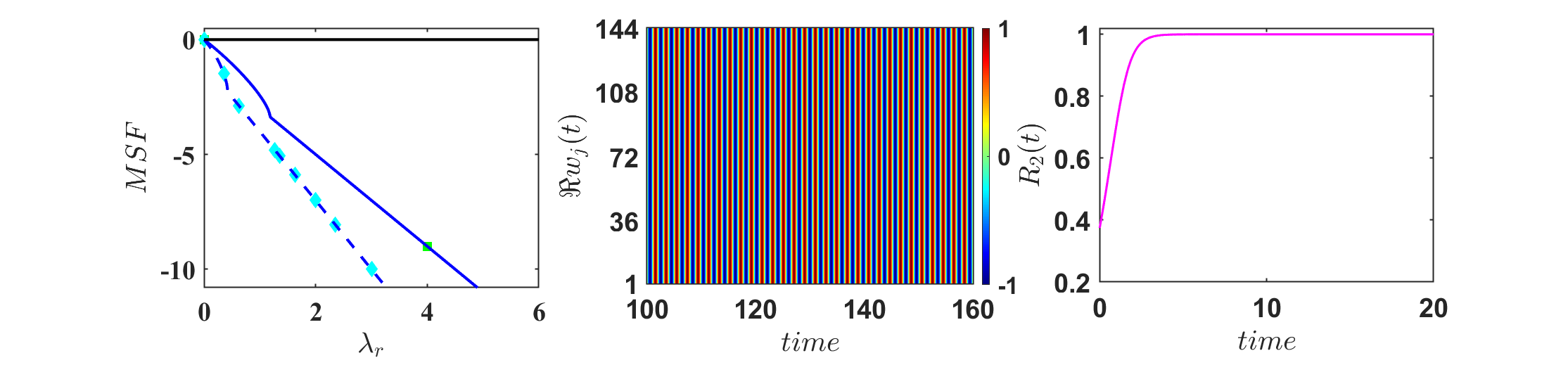}
	\caption{\textbf{Dynamics on the triangles of the waffle, $3$-simplicial complex}. Left panel : the MSF, solid blue line $\Gamma^{(\mathrm{II})}(\lambda)$, dashed blue line $\Gamma^{(\mathrm{I})}(\lambda)$, the cyan diamonds correspond to $\Gamma^{(\mathrm{I})}(\lambda_r)$, the green square to $\Gamma^{(\mathrm{II})}(\lambda_r)$. Because the MSF is never positive, the topological signals defined on the faces synchronize, as one can appreciate by looking at the middle panel where we report the real part of the topological signal, $\Re w_j(t)$. This behavior is also confirmed by the convergence to $1$ of the order parameter $R_2(t)$, as shown in the right panel. The remaining model parameters have been fixed to $\sigma = 1.0+4.3i$, $\beta = 1.0+1.1i$, $\mu^{\text{up}} = 1.0+0.8i$, $\mu^{\text{down}} = 1.0+1.5i$, $m_{\text{down}} = 5$, $m_{\text{up}} = 3$.}
	\label{fig:syncever}
\end{figure*}
\begin{figure*}[!ht]
	\centering
	\includegraphics[width=1.0\linewidth]{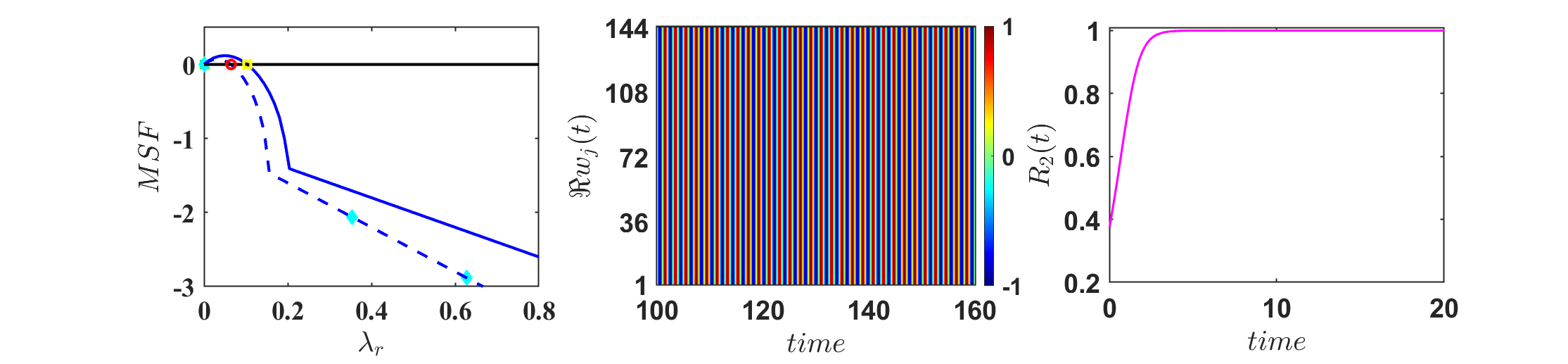}
	\caption{\textbf{Dynamics on the triangles of the waffle, $3$-simplicial complex}. Left panel : the MSF, solid blue line $\Gamma^{(\mathrm{II})}(\lambda)$, dashed blue line $\Gamma^{(\mathrm{I})}(\lambda)$, the cyan diamonds correspond to $\Gamma^{(\mathrm{I})}(\lambda_r)$, while the green square to $\Gamma^{(\mathrm{II})}(\lambda_r)$. The MSF is positive close to the origin but no eigenvalue $\lambda_r$ is close enough to the origin, hence the topological signals defined on the faces synchronize, as one can appreciate by looking at the middle panel where we report the real part of the topological signal, $\Re w_j(t)$. This behavior is also confirmed by the convergence to $1$ of the order parameter $R_2(t)$, as shown in the right panel. The remaining model parameters have been fixed to $\sigma = 1.0+4.3i$, $\beta = 1.0+1.1i$, $\mu^{\text{up}} = 1.0-5.8i$, $\mu^{\text{down}} = 1.0-5.5i$, $m_{\text{down}} = 5$, $m_{\text{up}} = 3$.}
	\label{fig:syncevernot}
\end{figure*}

\begin{figure*}[!ht]
	\centering
	\includegraphics[width=1.0\linewidth]{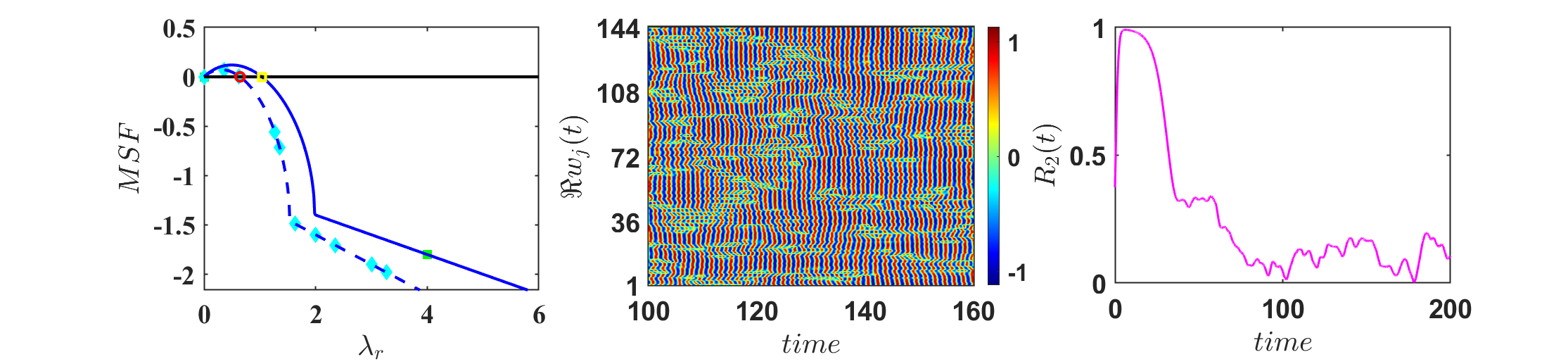}
	\caption{\textbf{Dynamics on the triangles of the waffle, $3$-simplicial complex}. Left panel : the MSF, solid blue line $\Gamma^{(\mathrm{II})}(\lambda)$, dashed blue line $\Gamma^{(\mathrm{I})}(\lambda)$, the cyan diamonds correspond to $\Gamma^{(\mathrm{I})}(\lambda_r)$ and the green square to$\Gamma^{(\mathrm{II})}(\lambda_r)$. The MSF is positive close to the origin but no eigenvalue $\lambda_r$ is close enough to the origin, hence the topological signals defined on the faces synchronize, as one can appreciate by looking at the middle panel where we report the real part of the topological signal, $\Re w_j(t)$. This behavior is also confirmed by the convergence to $1$ of the order parameter $R_2(t)$, as shown in the right panel. The remaining model parameters have been fixed to $\sigma = 1.0+4.3i$, $\beta = 1.0+1.1i$, $\mu^{\text{up}} = 0.1-0.58i$, $\mu^{\text{down}} = 0.1-0.55i$, $m_{\text{down}} = 5$, $m_{\text{up}} = 3$.}
	\label{fig:syncevernosynch}
\end{figure*}

\begin{figure*}[!ht]
	\centering
	\includegraphics[width=1.0\linewidth]{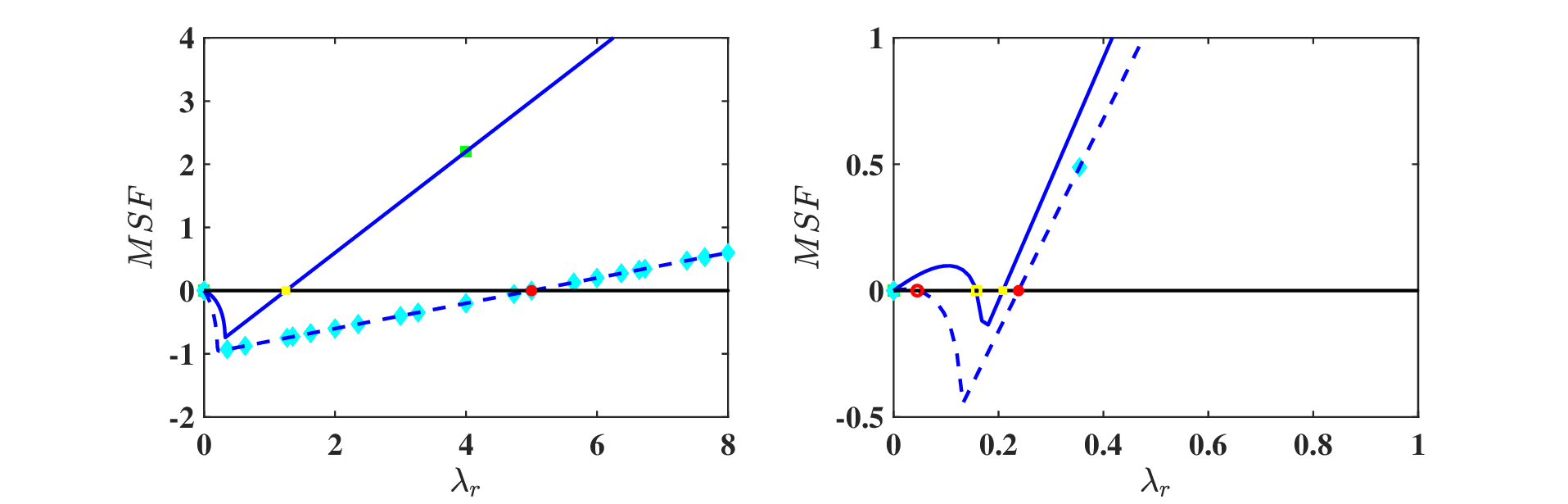}
	\caption{\textbf{``Special cases'' for the MSF}. Left panel : we report the case where Eqs.~\eqref{eq:syncsuff} are satisfied and indeed the derivative of $\Gamma^{(\mathrm{I})}$ and $\Gamma^{(\mathrm{II})}$ are negative at the origin, however $\mu_\Re^{\text{down}}<0$ and $\mu_\Re^{\text{up}}<0$ and thus $\Gamma^{(\mathrm{I})}$ and $\Gamma^{(\mathrm{II})}$ eventually become positive. In both panels cyan diamonds correspond to $\Gamma^{(\mathrm{I})}(\lambda_r)$ and the green square to $\Gamma^{(\mathrm{II})}(\lambda_r)$. The red dot denotes $\lambda_{\#}^{(\mathrm{I})}$ (Eq.~\eqref{eq:lambdaIdies}) while the yellow one $\lambda_{\#}^{(\mathrm{II})}$ (Eq.~\eqref{eq:lambdaIIdies}).  The remaining model parameters have been fixed to $\sigma = 1.0+4.3i$, $\beta = 1.0+1.1i$, $\mu^{\text{up}} = -0.4+0.8i$, $\mu^{\text{down}} = -0.1+1.5i$, $m_{\text{down}} = 3$, $m_{\text{up}} = 3$. Right panel : in this case Eqs.~\eqref{eq:syncsuff} are violated and the derivative of $\Gamma^{(\mathrm{I})}$ and $\Gamma^{(\mathrm{II})}$ are positive at the origin, moreover $\mu_\Re^{\text{down}}<0$ and $\mu_\Re^{\text{up}}<0$ and thus $\Gamma^{(\mathrm{I})}$ and $\Gamma^{(\mathrm{II})}$ eventually become positive. The red empty dot denotes $\lambda_*^{(\mathrm{I})}$ (Eq.~\eqref{eq:lambdaIstar}) while the red full dot denotes $\lambda_{\#}^{(\mathrm{I})}$ (Eq.~\eqref{eq:lambdaIdies}), The yellow empty dot denotes $\lambda_*^{(\mathrm{II})}$ (Eq.~\eqref{eq:lambdaIIstar}) while the yellow full dot denotes $\lambda_{\#}^{(\mathrm{II})}$ (Eq.~\eqref{eq:lambdaIIdies}). The remaining model parameters have been fixed to $\sigma = 1.0+4.3i$, $\beta = 1.0+1.1i$, $\mu^{\text{up}} = -2.4+0.8i$, $\mu^{\text{down}} = -2.1+1.5i$, $m_{\text{down}} = 3$, $m_{\text{up}} = 3$.}
	\label{fig:special}
\end{figure*}
\begin{figure*}[!ht]
	\centering
	\includegraphics[width=1.0\textwidth]{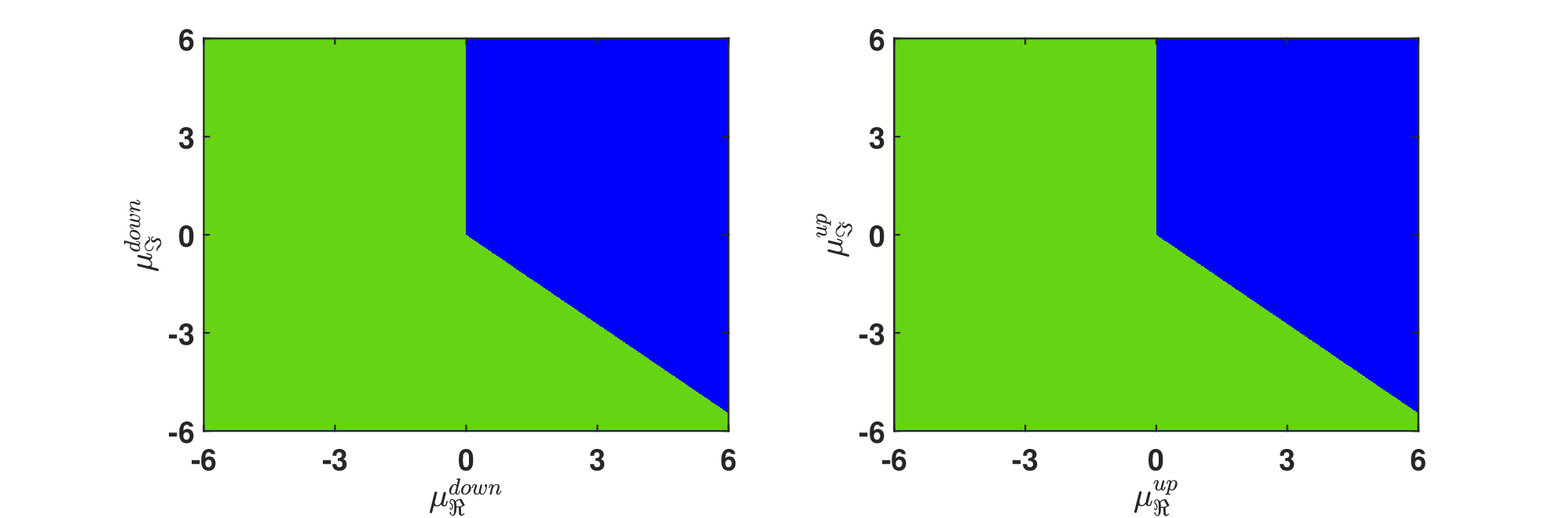}
	\caption{\textbf{The MSF in the plane $\mu^{\text{up}}$ and $\mu^{\text{down}}$}. We display $\Gamma^{(\mathrm{I})}$ (left panel) as a function of $\mu^{\text{down}}_\Re$ and $\mu^{\text{down}}_\Im$, and $\Gamma^{(\mathrm{II})}$ (right panel) as a function of $\mu^{\text{up}}_\Re$ and $\mu^{\text{up}}_\Im$. The blue regions correspond to negative MSF, i.e., $\Lambda_{max}<0$, while green one to positive MSF.}
	\label{fig:MSFupdown}
\end{figure*}
it will also be sufficient provided $\Gamma^{(\mathrm{I})}$ and $\Gamma^{(\mathrm{II})}$ do not increase and become positive for large $\lambda_r$. To check the last claim, let us consider the behavior of $\Gamma^{(\mathrm{I})}$ and $\Gamma^{(\mathrm{II})}$ for $\lambda_r\rightarrow \infty$. More precisely let us assume $\Lambda^{(a)}/\lambda_r \rightarrow \alpha^{(a)}$, $a=\mathrm{I}, \mathrm{II}$, for $\lambda_r\rightarrow \infty$.  Let us replace the latter claim into Eq.~\eqref{eq:Lambda2I} to obtain
\begin{widetext}
	\begin{align*}
		\left(\lambda_r \alpha^{(\mathrm{I})}\right)^2
		+\lambda_r \alpha^{(\mathrm{I})}
		\Big[
		2\sigma_\Re
		+\mu^{\text{down}}_\Re
		(m_{\text{down}}+1)
		|s|^{m_{\text{down}}-1}\lambda_r
		\Big]+
		|s|^{m_{\text{down}}-1}\lambda_r
		\Big[
		2\sigma_\Re\mu^{\text{down}}_\Re+
		\nonumber\\
		+2\beta_\Im\frac{\sigma_\Re}{\beta_\Re}\mu^{\text{down}}_\Im
		+m_{\text{down}}
		|s|^{m_{\text{down}}-1}
		\lambda_r
		|\mu^{\text{down}}|^2
		\Big]
		=0\, ,
	\end{align*}  
\end{widetext}
by factorizing $\lambda_r^2$ in the latter equation, we obtain
\begin{widetext}
	\begin{align*}
		\left( \alpha^{(\mathrm{I})}\right)^2
		+ \alpha^{(\mathrm{I})}
		\Big[
		\frac{2\sigma_\Re}{\lambda_r}
		+\mu^{\text{down}}_\Re
		(m_{\text{down}}+1)
		|s|^{m_{\text{down}}-1}
		\Big]+
		|s|^{m_{\text{down}}-1}
		\Big[\frac{
			2\sigma_\Re\mu^{\text{down}}_\Re}{\lambda_r}+
		\nonumber\\
		+\frac{1}{\lambda_r}2\beta_\Im\frac{\sigma_\Re}{\beta_\Re}\mu^{\text{down}}_\Im
		+m_{\text{down}}
		|s|^{m_{\text{down}}-1}
		|\mu^{\text{down}}|^2
		\Big]
		=0\, .
	\end{align*} 
\end{widetext}
Eventually passing to the limit $\lambda_r\rightarrow \infty$ allows to show that $\alpha^{(\mathrm{I})}$ is the solution of the following equation
\begin{widetext}
	\begin{equation}
		\label{eq:alphaa}
		(\alpha^{(\mathrm{I})})^2+\alpha^{(\mathrm{I})}\mu_{\Re}^{\text{down}}(m_{\text{down}}+1)|s|^{m_{\text{down}}-1}+|s|^{2(m_{\text{down}}-1)}m_{\text{down}} |\mu^{\text{down}}|^2=0\, ,
	\end{equation} 
\end{widetext}
and similarly for $\alpha^{(\mathrm{II})}$ once we replace $\text{down}$ with $\text{up}$. The latter equation can be solved to return
\begin{widetext}
	\begin{equation}
		\label{eq:alphaasol}
		\alpha^{(\mathrm{I})}_{\pm}=\frac{|s|^{m_{\text{down}}-1}}{2} \left[-\mu_{\Re}^{\text{down}}(m_{\text{down}}+1)\pm \sqrt{\left(\mu_{\Re}^{\text{down}}\right)^2(m_{\text{down}}+1)^2-4 m_{\text{down}} |\mu^{\text{down}}|^2}\right]\, .
	\end{equation} 
\end{widetext}

The real part of the largest of the two roots, $\alpha^{(\mathrm{I})}_{\pm}$, determines the asymptotic behavior of $\Lambda^{(\mathrm{I})}$. Let us prove that if $\mu_{\Re}^{\text{down}}<0$ then $\max\Re\alpha_{\pm}^{(\mathrm{I})}>0$.

Let us first consider $\left(\mu_{\Re}^{\text{down}}\right)^2(m_{\text{down}}+1)^2-4 m_{\text{down}} |\mu^{\text{down}}|^2<0$, namely $\alpha^{(\mathrm{I})}_{\pm}$ are complex conjugate numbers, then
\begin{equation}
	\label{eq:RealphaaI}
	\Re\alpha^{(\mathrm{I})}_{\pm}=-\frac{|s|^{m_{\text{down}}-1}}{2} \mu_{\Re}^{\text{down}}(m_{\text{down}}+1)\, ,
\end{equation}
that assumes positive values if and only if $\mu_{\Re}^{\text{down}}<0$. Let us now consider the remaining case where $\alpha^{(\mathrm{I})}_{\pm}$ are real numbers. If $\mu_{\Re}^{\text{down}}<0$, then one clearly has
\begin{equation}
	\label{eq:RealphaII}
	\alpha^{(\mathrm{I})}_{+} >0 \, .
\end{equation}
On the other hand if $\mu_{\Re}^{\text{down}}>0$ then
\begin{equation}
	\label{eq:RealphaIII}
	\alpha^{(\mathrm{I})}_{-}<\alpha^{(\mathrm{I})}_{+} <0 \, .
\end{equation}
One can thus conclude that if $\mu^{\text{down}}_\Re<0$ then $\Gamma^{(\mathrm{I})}(\lambda)$ eventually becomes positive, and similarly for $\Gamma^{(\mathrm{II})}(\lambda)$ if $\mu^{\text{up}}_\Re<0$. In the former case it exists
\begin{equation}
	\label{eq:lambdaIdies}
	\lambda^{(\mathrm{I})}_{\#}=\frac{-2\sigma_\Re}{\mu^{\text{down}}_\Re (m_{\text{down}}+1) |s|^{m_{\text{down}}-1}}>0\, ,
\end{equation}
such that $\Gamma^{(\mathrm{I})}(\lambda^{(\mathrm{I})}_{\#})=0$ and $\Gamma^{(\mathrm{I})}(\lambda)>0$ for all $\lambda >\lambda^{(\mathrm{I})}_{\#}$; and in the latter case there exists 
\begin{equation}
	\label{eq:lambdaIIdies}
	\lambda^{(\mathrm{II})}_{\#}=\frac{-2\sigma_\Re}{\mu^{\text{up}}_\Re (m_{\text{up}}+1) |s|^{m_{\text{up}}-1}}>0\, ,
\end{equation}
such that $\Gamma^{(\mathrm{II})}(\lambda^{(\mathrm{II})}_{\#})=0$ and $\Gamma^{(\mathrm{II})}(\lambda)>0$ for all $\lambda >\lambda^{(\mathrm{II})}_{\#}$.

In Fig.~\ref{fig:syncever} we show the result of a simulation with parameters satisfying the condition for synchronization of topological signals defined on triangles, faces of the tetrahedra of the waffle, e.g., a $3$-simplicial complex  composed of $N_0=36$ nodes, $N_1=144$ links, $N_2=144$ triangles and $N_3=36$ tetrahedra. Let us remember that the latter simplicial complex satisfies  conditions~\eqref{eq:BBpu} with $k=2$ and thus the synchronous manifold does exist. From the presented results one can observe that the MSF is never positive (see left panel), indeed the derivative at $0$ is negative, $\mu_\Re^{\text{down}}>0$ and  $\mu_\Re^{\text{up}}>0$, and the system synchronizes, as we can observe by the time evolution of the real part of the signal, $\Re w_j(t)$ (middle panel), as well by the convergence to $1$ of the order parameter of topological signals associated to $k$-simplexes (right panel)
\begin{equation}
	\label{eq:orderparam}
	R_k(t)=\frac{1}{N_k |s|}\Big | \sum_j w_j(t) \Big | \, .
\end{equation}

Let us observe that if the above conditions are violated (or at least one), namely there exist $x>0$ for which $\Gamma^{(a)}(x)>0$, $a=\mathrm{I},\mathrm{II}$, one can still have synchronization provided the eigenvalues of the Hodge-Laplacian matrices lay in the complementary regions, i.e., $\Gamma^{(a)}(\lambda_r)<0$. To be more precise if the first of Eqs.~\eqref{eq:syncsuff} is violated, then $\Gamma^{(\mathrm{I})}(\lambda)$ vanishes at 
\begin{equation}
	\label{eq:lambdaIstar}
	\lambda_*^{(\mathrm{I})}=-2\frac{\sigma_\Re}{m_{\text{down}}|\mu^{\text{down}}|^2 |s|^{m_{\text{down}}-1}}\left(\mu^{\text{down}}_\Re+\frac{\beta_\Im}{\beta_\Re}\mu^{\text{down}}_\Im\right)
\end{equation}
and similarly $\Gamma^{(\mathrm{II})}(\lambda)$ vanishes at 
\begin{equation}
	\label{eq:lambdaIIstar}
	\lambda_*^{(\mathrm{II})}=-2\frac{\sigma_\Re}{m_{\text{up}}|\mu^{\text{up}}|^2 |s|^{m_{\text{up}}-1}}\left(\mu^{\text{up}}_\Re+\frac{\beta_\Im}{\beta_\Re}\mu^{\text{up}}_\Im\right)\, .
\end{equation}
So the MSF starts at zero, it increases because the first derivative is positive but then it decreases steadily to become negative at $\lambda_*^{(\mathrm{I})}$ or $\lambda_*^{(\mathrm{II})}$, hence if for all $r>\beta_k$ it holds true
\begin{equation}
	\label{eq:synccondbis}
	\lambda_r >\lambda_*^{(\mathrm{I})} \text{ and }\lambda_r >\lambda_*^{(\mathrm{II})} \, ,
\end{equation}
then we have synchronization.
\begin{figure*}[!ht]
	\centering
	\includegraphics[width=1.0\linewidth]{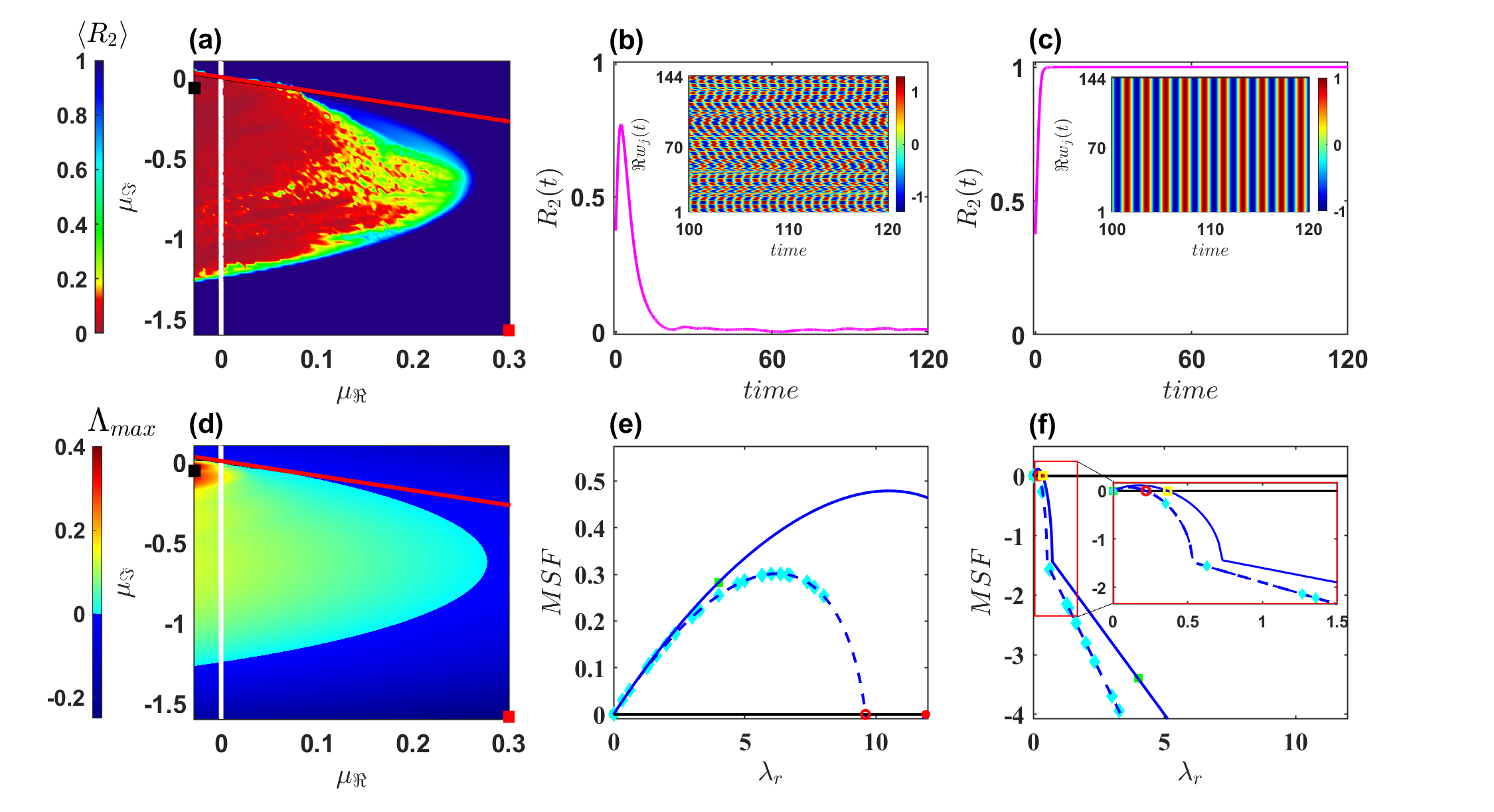}
	\caption{\textbf{Synchronization transition of the triangle signals of the waffle, $3$-simplicial complex of Stuart-Landau oscillators with the two complex coupling weights satisfy} $\mu^{\text{down}}=\mu^{\text{up}}=\mu$. Panels (a) and (d) refer, respectively, to the time-average synchronization order parameter $\langle R_2\rangle$, and the maximum Lyapunov exponent $\Lambda_{max}$ (given in Eq. \eqref{eq:MSFSL}) of those for class I and class II perturbations in the complex plane of $\mu$. Two points (squares) on the surface plot are displaying the desynchronous state (black square) and a sync state(red square). Panels (b) and (c) show the temporal evolution of the order parameter at a desynchronized point $\mu=-0.028-0.053i$, and a synchronized point $\mu=0.3-1.6i$, respectively, by the magenta curves. Panels (e) and (f), refer, respectively, to the two MSFs at the desynchronized point $\mu=-0.028-0.053i$, and the synchronized point $\mu=0.3-1.6i$, solid blue line $\Gamma^{(\mathrm{II})}(\lambda)$, dashed blue line $\Gamma^{(\mathrm{I})}(\lambda)$, the cyan diamonds correspond to $\Gamma^{(\mathrm{I})}(\lambda_r)$ and the green squares correspond to $\Gamma^{(\mathrm{II})}(\lambda_r)$. The insets in panels (b) and (c) display the corresponding time series of the triangle signals. The inset in panel (f) shows a zoomed-in view of panel (f). The model parameters are chosen as $\sigma = 1.0 + 4.3i$, $\beta = 1.0 + 1.1i$, $m_\text{up} = 3$, and
		$m_\text{down} = 5$. The red and white straight lines on the surface plots of the first column are $\mu_\Re+1.1\mu_\Im=0$, and $\mu_\Re=0$, respectively.}
	\label{fig:triangle_signal}
\end{figure*}
\begin{figure*}[!ht]
	\centering
	\includegraphics[width=1.0\linewidth]{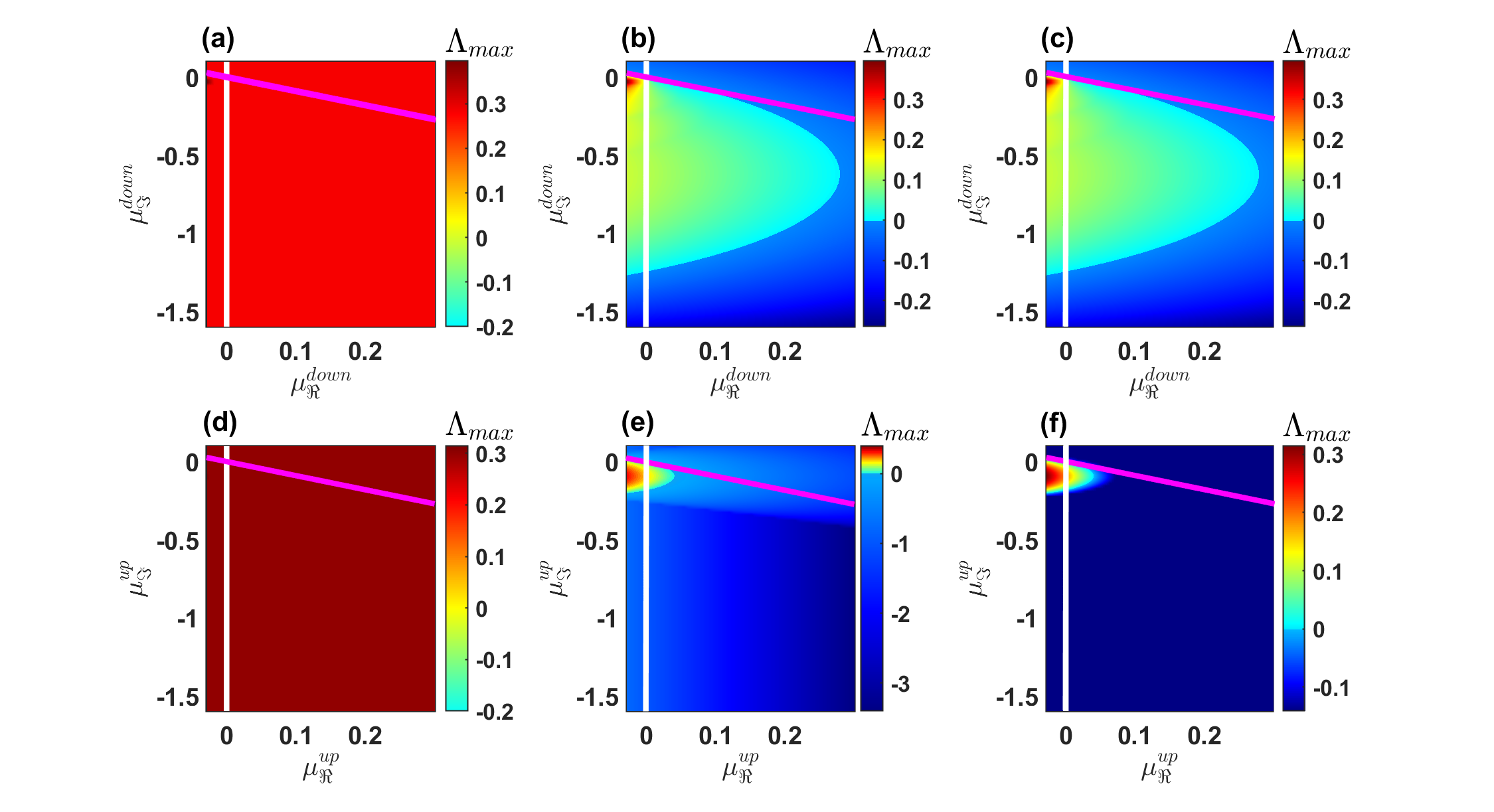}
	\caption{\textbf{Maximum Lyapunov exponent along $\Lambda_{max}$ (given in eq. \eqref{eq:MSFSL}) along the transverse mode of the perturbations for the triangle signals of the waffle, $3$-simplicial complex of Stuart-Landau oscillators.} Panels (a), (b), and (c) depict $\Lambda_{max}$ in the complex $\mu^\text{down}$ plane for three representative fixed values of the up coupling weight $\mu^\text{up}$, viz., $\mu^\text{up}=-0.028-0.053i$ fro the desync region, $\mu^\text{up}=0$, and $\mu^\text{up}=0.3-1.6i$ from the sync region in Fig. \ref{fig:triangle_signal}(a), respectively. Panels (d), (e) and (f) show $\Lambda_{max}$ in the complex $\mu^\text{up}$ plane for fixed values of the down coupling weight $\mu^\text{down}$, again chosen in the desynchronized regime ($\mu^\text{down}=-0.028-0.053i$), $\mu^\text{down}=0$, and in the synchronized regime ($\mu^\text{down}=0.3-1.6i$), respectively. The magenta and white straight lines on the surface plots of the first row are $\mu^\text{down}_\Re+1.1\mu^\text{down}_\Im=0$, and $\mu^\text{down}_\Re=0$, respectively. Similarly, the magenta and white straight lines on the surface plots of the second row are $\mu^\text{up}_\Re+1.1\mu^\text{up}_\Im=0$, and $\mu^\text{up}_\Re=0$, respectively.}
	\label{fig_up_down_triangle}
\end{figure*}
In Fig.~\ref{fig:syncevernot} we display the result of a simulation with parameters that do not satisfy the condition~\eqref{eq:syncsuff} for topological signals defined on triangles, faces of the tetrahedra of the waffle. The MSF is positive close the origin (see left panel), however there are no eigenvalues in the positive region and thus the system synchronizes, as we can observe by the time evolution of the real part of the signal, $\Re w_j(t)$ (middle panel), as well by the order parameter that converges to $1$ (right panel). On the other hand in Fig.~\ref{fig:syncevernosynch} we show a case where condition~\eqref{eq:syncsuff} is not satisfied and moreover there are eigenvalues close to the origin, one can observe that the system does not synchronize.

Let us conclude this section by considering two ``special cases'', namely those in which the MSF becomes asymptotically positive and thus synchronization is not guaranteed if the eigenvalues or the coupling are too large. This can happen both in the case the derivative of $\Gamma^{(\mathrm{I})}$ and $\Gamma^{(\mathrm{II})}$ are negative at the origin or when they are positive. In the first case (see left panel of Fig.~\ref{fig:special}), i.e., Eqs.~\eqref{eq:syncsuff} hold true, one can have synchronization if and only if the Laplace eigenvalues are small enough, namely for all $r>1$
\begin{equation}
	\label{eq:condspecA}
	\lambda_r < \lambda_{\#}^{(\mathrm{I})}\text{ and }\lambda_r < \lambda_{\#}^{(\mathrm{II})}\,.
\end{equation}
In the second case, i.e., Eqs.~\eqref{eq:syncsuff} do not hold true, one can have synchronization if and only if the spectrum lies in a given interval (see right panel of Fig.~\ref{fig:special}), more precisely for all $r>\beta_k$ one should have
\begin{equation}
	\label{eq:condspecB}
	\lambda_{*}^{(\mathrm{I})} < \lambda_r < \lambda_{\#}^{(\mathrm{I})}\text{ and }\lambda_{*}^{(\mathrm{II})} < \lambda_r < \lambda_{\#}^{(\mathrm{II})}\,.
\end{equation}

To a have a more complete view, we display in Fig.~\ref{fig:MSFupdown} the MSF (left panel $\Gamma^{(\mathrm{I})}$ and right panel $\Gamma^{(\mathrm{II})}$) in the plane $\mu^{\text{down}}$ and $\mu^{\text{up}}$. The remaining parameters are $\sigma = 1.0+4.3i$, $\beta = 1.0+1.1i$, $m_{\text{down}} = 5$, $m_{\text{up}} = 3$. Blue regions correspond to negative MSF and thus synchronization is possible on any simplicial complex, while the green ones to a positive MSF and hence synchronization is not guaranteed, it will depend on the choice of the simplicial complex and of its spectrum as explained above. One can observe that in both panels the blue region is the intersection of the half plane given by Eqs.~\eqref{eq:syncsuff} and the conditions $\mu_\Re^{\text{down}}>0$ and  $\mu_\Re^{\text{up}}>0$.

We decided to complement the latter results with dedicated numerical simulations of the SL system defined on the triangles of the $3$-waffle, namely by using a well defined simplicial complex. We first consider equal complex coupling strengths, i.e., $\mu^{\text{down}}=\mu^{\text{up}}=\mu$, in order to explore the synchronization region in the common complex coupling space. The results are shown in Fig.~\ref{fig:triangle_signal}. Panel (a) displays the time-averaged order parameter $\langle R_2 \rangle$ in the complex $\mu$ plane and one can clearly appreciate the existence of regions of desynchronized (green) and synchronized dynamics (blue), the former corresponding to $\langle R_2 \rangle \approx 0$ while the latter to $\langle R_2 \rangle \approx 1$. The red line corresponds to the condition~\eqref{eq:syncsuff} while the white vertical line to $\mu_\Re=0$. By comparing panel (a) with Fig.~\ref{fig:MSFupdown} we observe that the region given by $\mu_\Re>0$ and $\mu_\Re+\frac{\beta_\Im}{\beta_\Re}\mu_\Im >0$ is associated in both cases to synchronization, indeed $\langle R_2 \rangle=1$ and $\Lambda_{max}<0$. On the other hand the remaining regions demand some explanation; indeed they contain both synchronous (blue) and non-synchronous solutions (green) (see Fig.~\ref{fig:triangle_signal}a) while Fig.~\ref{fig:MSFupdown} only predict desynchronization (green). However let us emphasize again that parameters in the latter region can be associated with synchronization provided the spectrum of the Hodge-Laplacian matrix, $\mathbf{L}_2$, returns $\Lambda_{max}<0$. This is indeed the case as shown in panel (d), where we report the value of $\Lambda_{max}$ computed by using the spectrum of the $3$-waffle; the region $\mu_\Re+\frac{\beta_\Im}{\beta_\Re}\mu_\Im <0$ is divided into two subregions, one associated to synchronization (blue) and the other to desynchronization (green). This claim is confirmed by considering two orbits, one associated to $\mu=-0.028-0.053i$ (lying in the green region) and the second to $\mu=0.3-1.6i$ (lying in the blue region), whose order parameter time evolution is reported in panels (b) and (c), the former orbit does not synchronize, $R_2(t)\rightarrow 0$, while the latter does, $R_2(t)\rightarrow 1$. Panels (e) and (f) show the MSF (blue curves) together with $\Lambda_{max}$ and we can conclude that $\Lambda_{max}>0$ for $\mu=-0.028-0.053i$ (panel (e)) while $\Lambda_{max}<0$ for $\mu=0.3-1.6i$ (panel (f)) even if the MSF assumes positive values. The insets in panels (b) and (c) display the corresponding time series of triangle signals, confirming the transition from incoherent to coherent dynamics.

To further clarify the individual roles of the two coupling channels, we analyze the behavior of the maximum Lyapunov exponent $\Lambda_{\max}$ by varying the coupling weights independently, as shown in Fig.~\ref{fig_up_down_triangle}. Panels~(a)--(c) depict $\Lambda_{\max}$ in the complex $\mu^{\mathrm{down}}$ plane for three representative fixed values of the up coupling weight $\mu^{\mathrm{up}}$, chosen respectively from the desynchronized region ($\mu^{\mathrm{up}}=-0.028-0.053i$), at $\mu^{\mathrm{up}}=0$, and from the synchronized region ($\mu^{\mathrm{up}}=0.3-1.6i$) identified in Fig.~\ref{fig:triangle_signal}(d). Panels~(d)--(f) present the complementary analysis in the complex $\mu^{\mathrm{up}}$ plane for fixed values of $\mu^{\mathrm{down}}$, again chosen in the desynchronized regime ($\mu^{\mathrm{down}}=-0.028-0.053i$), at $\mu^{\mathrm{down}}=0$, and in the synchronized regime ($\mu^{\mathrm{down}}=0.3-1.6i$). When either of the two coupling weights $\mu^{\mathrm{up}}$, $\mu^{\mathrm{down}}$ is taken from the desynchronized regime, $\Lambda_{\max}$ remains positive over the entire $\mu^{\mathrm{down}}$, and $\mu^{\mathrm{up}}$ planes, respectively (see panels (a) and (d)), indicating that global synchronization is not achievable irrespective of the down coupling strength. On the other hand, fixing $\mu^{\mathrm{down}}$, $\mu^{\mathrm{up}}$ either at zero or in the synchronized regime yields regions with $\Lambda_{\max}<0$, where synchronization is entirely controlled by the up coupling channel. In these cases, the resulting synchronization region either coincides (see panels (b), (c))  with or expands (see panels (e), (f)) beyond that obtained in Fig.~\ref{fig:triangle_signal}(d), depending on the specific coupling channel being varied.

Overall, Fig.~\ref{fig_up_down_triangle} demonstrates that if one coupling weight is chosen from the desynchronized region, global synchronization is suppressed across the entire parameter space. Conversely, when one coupling weight is selected from the synchronized region or fixed at zero, the emergence of synchronization is completely dictated by the other coupling parameter, leading to synchronization regions that are preserved or enhanced relative to the common coupling scenario. These results highlight the asymmetric yet cooperative roles of the down and up coupling channels in shaping the global synchronization landscape.

\par For completeness, we refer the reader to Appendix~\ref{sec:linksignal}, where we present additional results on the synchronization behavior of link signal ($k=1$) defined on a cell complex. While the main text focuses on triangle signals ($k=2$) on simplicial complexes, the appendix demonstrates that similar mechanisms govern synchronization in lower-dimensional settings. In particular, it highlights how the interplay between the down and up coupling channels shapes the synchronization patterns for link signals, thereby providing complementary evidence supporting the generality of our framework.

\section{Conclusion}
\label{sec:conc}
In this work, we developed a general theoretical framework to study 
synchronization of topological signals defined on higher-order topological structures where the coupling is realized separately with the up and down Hodge-Laplacian matrix. The formulation provides a unified description of the dynamics of signals supported on nodes, links, and higher-dimensional simplexes. The model involves two coupling parameters that regulate the interactions through down- and up-dimensional simplexes. 
We analyze the stability of the globally synchronized state of the topological signals in the parameter space spanned by these coupling weights. By using the spectral properties of the corresponding Hodge-Laplacian
operators, we analyzed the stability of global synchronization state of the topological signals through a generalized MSF approach.

To validate the theoretical predictions, we developed in detail the general framework to the case of topological Stuart-Landau oscillators and we supported our findings with dedicated numerical simulations. Our numerical investigations reveal that the interplay between the two coupling weights gives rise to a rich organization of dynamical regimes in the coupling space, by including desynchronized and synchronized states. We have presented results for triangle signals and we have shown that they exhibit a complex behavior, where synchronization emerges from the cooperative action of the two coupling channels, while competing effects can destabilize the synchronous state.

The stability analysis identifies the regions of stable synchronization, confirming that the emergence of coherence is controlled by the combined effect of the two interaction pathways. Overall, our results demonstrate that higher-order topology and multi-channel coupling play a fundamental role in shaping collective dynamics, providing new insights into synchronization phenomena beyond pairwise network interactions. 
\par Beyond the example considered here, the proposed framework may be
relevant to a variety of complex systems in which different types of
topological interactions can act through independent coupling channels.
For example, in brain dynamics, interactions among neural populations may involve distinct down- and up-order structural pathways, while in transport and flow systems different channels may represent complementary routes for the propagation of dynamical signals~\cite{febbe2026}. Similarly, social coordination and communication systems may involve interactions within groups as well as between groups, which can naturally give rise to independent coupling mechanisms. The separation of the down and up Hodge-Laplacian couplings provides a natural mathematical framework for describing such situations.
\par Several directions remain open for future investigation. The present
analysis considers oscillators on a static topology, and its extension to time-varying simplicial or cell complexes would broaden the applicability of the framework.
Similarly, it would be interesting to investigate more general nonlinear
coupling functions and to determine the conditions under which the
spectral decomposition and corresponding master stability analysis remain tractable. These extensions could provide a more general framework for understanding synchronization in dynamical systems with evolving topological structures and heterogeneous interaction mechanisms.

\appendix
\section{Synchronization of link topological signal ($k=1$) in a cell complex}\label{sec:linksignal}
In the main text, we have considered global topological synchronization of Stuart-Landau oscillators defined on triangles of the waffle, a $3$-simplex. While the analysis for the $0$-simplices, i.e., nodes, is standard and has already been studied in the literature, the same question for $1$-signals, i.e., SL defined on links, has, in some sense, a straightforward answer: synchronization is never achieved. This claim is rooted in the fact that the vector $\mathbf{u}$ does not belong to the kernel of $\mathbf{L}_1$ if the simplicial complex contains triangles~\cite{carletti2023global}.
\begin{figure*}[!ht]
	\centering
	\includegraphics[width=1.0\linewidth]{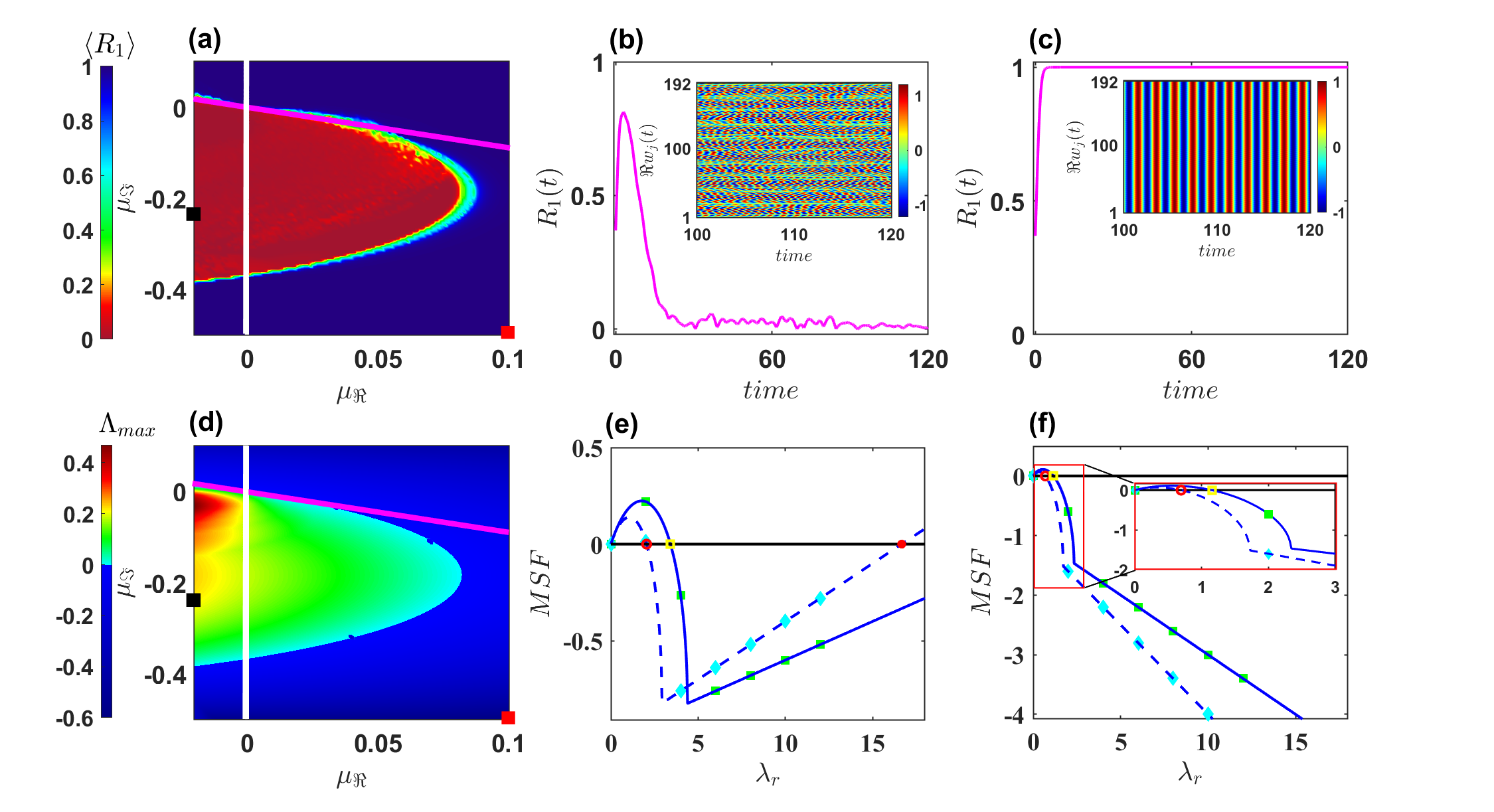}
	\caption{\textbf{Synchronization transition of the link signals on a balanced cell complex of Stuart-Landau oscillators.} (a) and (d) refer, respectively, to the time-averaged synchronization order parameter $\langle R_1 \rangle$, and the maximum Lyapunov exponent $\Lambda_{max}$ (given in eq. \eqref{eq:MSFSL}) along the transverse mode of the perturbations in the complex plane of common weights $\mu^\text{up}=\mu^\text{down}=\mu$. Panels (b) and (c) show the temporal evolution of the order parameter at a desynchronized point
		$\mu=-0.02-\,0.23i$ and a synchronized point $\mu=0.1-0.5i$, respectively by the magenta curves. The marked points (squares) on the
		surface represent two dynamical regimes of the system: desynchronized
		state ($\mu=-0.02-0.23i$~indicated by a black square) and synchronized state ($\mu=0.1-0.5i$~indicated by a red square). Panels (e) and (f), refer, respectively, to the two MSFs at the desynchronized point $\mu=-0.02-0.23i$, and the synchronized point $\mu=0.1-0.5i$, solid blue line $\Gamma^{(\mathrm{II})}(\lambda)$, dashed blue line $\Gamma^{(\mathrm{I})}(\lambda)$, the cyan diamonds correspond to $\Gamma^{(\mathrm{I})}(\lambda_r)$ and the green squares correspond to $\Gamma^{(\mathrm{II})}(\lambda_r)$. The insets in panels (b) and (c) display the corresponding time series of the triangle signals. The inset in panel (f) shows a zoomed-in view of panel (f). The model
		parameters are chosen as $\sigma = 1.0 +
		4.3\mathrm{i}$, $\beta = 1.0 + 1.1\mathrm{i}$, $m = 5$, and $n = 3$. The magenta and white straight lines on the surface plots of the first column are $\mu_\Re+1.1\mu_\Im=0$, and $\mu_\Re=0$, respectively.}
	\label{fig:link_sync}
\end{figure*}
\begin{figure*}[!ht]
	\centering
	\includegraphics[width=1.0\linewidth]{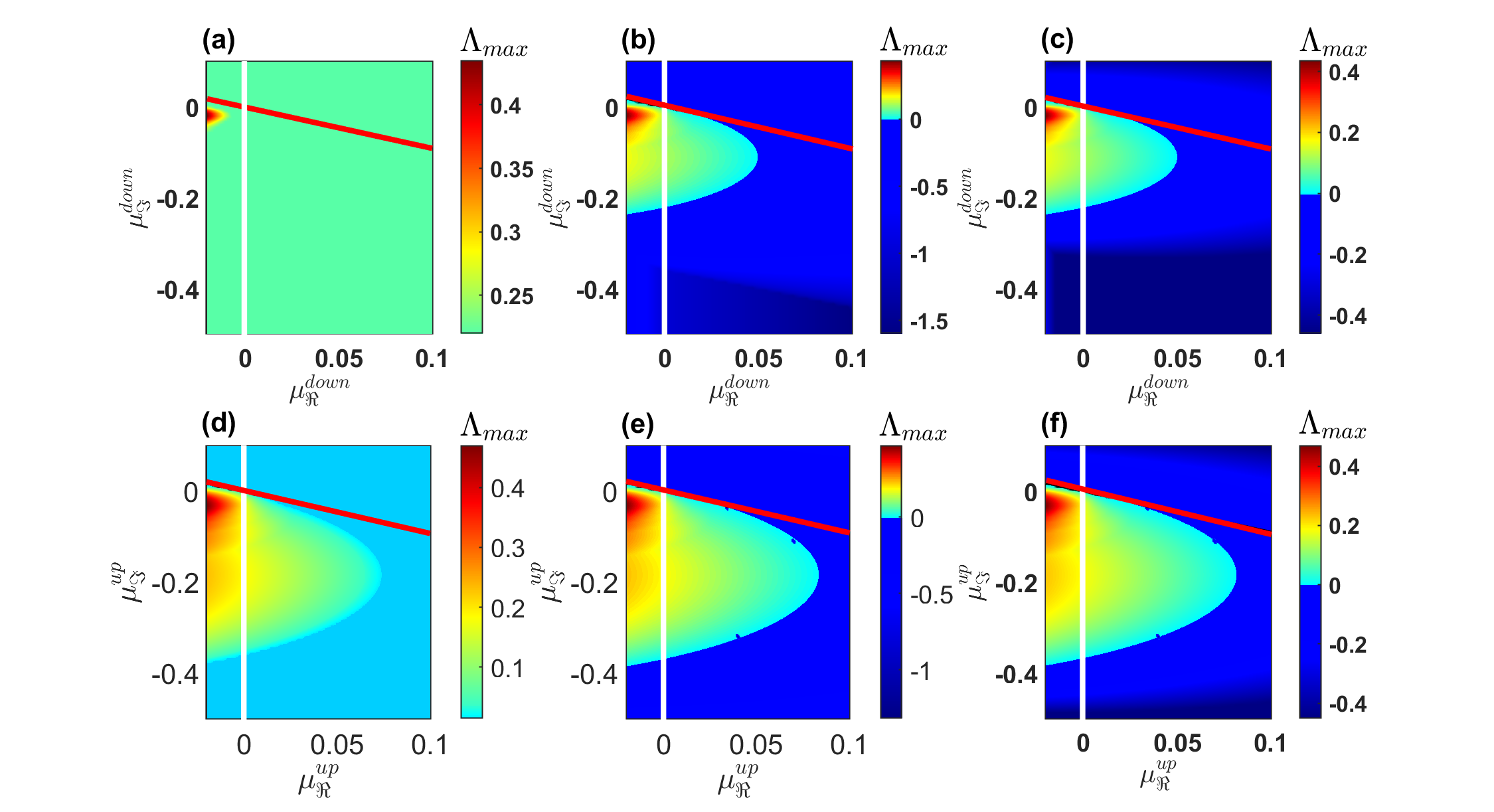}
	\caption{\textbf{Maximum Lyapunov exponent $\Lambda_{max}$ (given in eq. \eqref{eq:MSFSL}) along the transverse mode of the perturbations of link signals on a balanced cell complex of Stuart--Landau oscillators.} Panels (a), (b), and (c) show $\Lambda_{max}$ in the complex $\mu^\text{down}$ plane for fixed values of the up coupling weight $\mu^\text{up}$, chosen respectively $\mu^\text{up}=-0.02-0.23i$ in the desynchronized regime, $\mu^\text{up}=0.0$, and $\mu^\text{up}=0.1-0.5i$ in the synchronized regime. Panels (d), (e) and (f) display $\Lambda_{max}$ in the complex $\mu^\text{up}$ plane for fixed values of the down coupling weight $\mu^\text{down}$, again chosen respectively $\mu^\text{up}=-0.02-0.23i$ in the desynchronized regime, $\mu^\text{up}=0.0$, and $\mu^\text{up}=0.1-0.5i$ in the synchronized regime. The black and white straight lines on the surface plots of the first row are $\mu^\text{down}_\Re+1.1\mu^\text{down}_\Im=0$, and $\mu^\text{down}_\Re=0$, respectively. Similarly, the black and white straight lines on the surface plots of the second row are $\mu^\text{up}_\Re+1.1\mu^\text{up}_\Im=0$, and $\mu^\text{up}_\Re=0$, respectively.}
	\label{fig_up_down_link}
\end{figure*}
However we can study a similar question by replacing the simplicial complex with a cell complex for which the above constraint does not hold true anymore. We therefore consider a two-dimensional oriented cell complex whose $2$-cells are filled squares bounded by oriented links. The orientations are chosen such that the homogeneous vector $\mathbf{u} = (1,1,\dots,1)^\top$  belongs to the kernel of $\mathbf{L}_1$, i.e.,
\[
\mathbf{L}_1 \mathbf{u} = 0\, .
\]
The link signals are described by complex-valued Stuart-Landau oscillators interacting through both the down and up Hodge-Laplacian operators. The governing equations read again
\begin{widetext}
	\begin{equation}
		\dot{w}_\ell = \sigma w_\ell - \beta w_\ell |w_\ell|^2
		- \mu^{\text{down}} \sum_j L^{\mathrm{down}}_1(\ell,j)\, w_j |w_j|^{m-1}
		- \mu^\text{up} \sum_j L^{\mathrm{up}}_1(\ell,j)\, w_j |w_j|^{n-1}\, ,
	\end{equation} 
\end{widetext}  
where $\ell = 1,\dots,N_1$, and $\mu^{\text{down}}$, $\mu^\text{up}$ denote the complex coupling weights associated with the down and up interactions, respectively.

We now turn to the synchronization properties of link signals on a $3-$dimensional balanced cell complex composed of $N_0=64$ $0-$cells (or nodes), $N_1=192$ $1-$cells (or links), $N_2=192$ $2-$cells (or filled squares), and $N_3=64$ $3-$cells (or cubes), as illustrated in Fig.~\ref{fig:link_sync}, where the two coupling weights are taken equal, i.e., $\mu^{\mathrm{up}}=\mu^{\mathrm{down}}=\mu$. Panels~(a) and (d) show, respectively, the time-averaged synchronization order parameter $\langle R_1 \rangle$ and the maximum Lyapunov exponent $\Lambda_{\max}$ in the complex $\mu$ plane. A clear transition between desynchronized and synchronized regimes is observed: regions with $\langle R_1 \rangle \approx 0$ correspond to incoherent dynamics, while those with $\langle R_1 \rangle \approx 1$ indicate the emergence of global synchronization. This behavior is fully consistent with the sign of $\Lambda_{\max}$, as negative values identify stable synchronized states, whereas positive values correspond to instability of the synchronous manifold.

To further illustrate these regimes, panels~(b) and (c) report the temporal evolution of the order parameter for two representative values of the coupling strength. For $\mu=-0.02-0.23i$, the order parameter remains small and fluctuating in time, confirming the desynchronized nature of the dynamics. In contrast, for $\mu=0.1-0.5i$, the system rapidly converges to a coherent state with $\langle R_1 \rangle \to 1$, signaling the onset of global synchronization. The insets display the corresponding time series of the link signals, further highlighting the transition from incoherent to coherent behavior.

Panels~(e) and (f) provide additional insight through the corresponding MSF evaluated at the two representative points. In the desynchronized case, the MSF attains positive values for part of the spectrum, implying $\Lambda_{\max} > 0$ and thus instability of the synchronized state. Conversely, in the synchronized case, both $\Gamma^{(\mathrm{I})}(\lambda)$ and $\Gamma^{(\mathrm{II})}(\lambda)$ remain negative over the relevant eigenvalues, ensuring $\Lambda_{\max} < 0$ and stability of the synchronous manifold.

Overall, Fig.~\ref{fig:link_sync} demonstrates that, similarly to the case of triangle signals, synchronization of link signals on a balanced cell complex is governed by the interplay between the complex coupling parameter and the spectral properties of the underlying topology. The agreement between the order parameter, the MSF, and the Lyapunov analysis confirms the validity of the theoretical framework in predicting synchronization transitions for link dynamics.

To further investigate the individual roles of the two coupling channels for link signals, we analyze the behavior of the maximum Lyapunov exponent $\Lambda_{\max}$ by varying the coupling weights independently, as shown in Fig.~\ref{fig_up_down_link}. Panels~(a)--(c) display $\Lambda_{\max}$ in the complex $\mu^{\mathrm{down}}$ plane for fixed values of the up coupling weight $\mu^{\mathrm{up}}$, chosen respectively in the desynchronized regime ($\mu^{\mathrm{up}}=-0.02-0.23i$), at $\mu^{\mathrm{up}}=0$, and in the synchronized regime ($\mu^{\mathrm{up}}=0.1-0.5i$). Panels~(d)--(f) present the complementary analysis in the complex $\mu^{\mathrm{up}}$ plane for fixed values of the down coupling weight $\mu^{\mathrm{down}}$, again selected in the desynchronized regime ($\mu^{\mathrm{down}}=-0.02-0.23i$), at $\mu^{\mathrm{down}}=0$, and in the synchronized regime ($\mu^{\mathrm{down}}=0.1-0.5i$).

A consistent pattern emerges across both sets of panels. When either of the two coupling weights is fixed in the desynchronized regime, $\Lambda_{\max}$ remains positive over the entire parameter plane of the other coupling, indicating that global synchronization cannot be achieved regardless of its value (see panels (a) and (d)). In contrast, when one coupling weight is fixed either at zero or within the synchronized regime, extended regions with $\Lambda_{\max}<0$ appear, where synchronization is stabilized and entirely governed by the remaining coupling channel. In these cases, the resulting synchronization regions either closely resemble (see panels (e) and (f)) or extend (see panels (b) and (c)) beyond those observed in the common coupling scenario (Fig.~\ref{fig:link_sync}(d)), depending on whether the up or down coupling is varied.

Overall, Fig.~\ref{fig_up_down_link} confirms that the emergence of synchronization in link signals on a balanced cell complex is not controlled by either coupling channel independently, but rather by their combined effect. In particular, selecting one coupling weight from the desynchronized regime suppresses synchronization entirely, whereas fixing one coupling in the synchronized regime or at zero allows the other coupling channel to drive the system toward global coherence. This highlights the cooperative interplay between the down and up coupling mechanisms in determining the stability of the synchronized state.

\section*{Conflict of Interest}
The authors declare that they have no conflict of interest.

\section*{Data accessibility}

The codes used in the simulations for this article are available openly on the
GitHub repository \cite{Web}. This article does not contain any additional data.

\section*{Acknowledgements}

P. Pal acknowledges financial support from the University Grants Commission (UGC), India, through the Senior Research Fellowship (SRF) scheme [NTA Ref. No. 191620041800].

\bibliographystyle{apsrev4-2} 
\bibliography{static_signal}

\begin{thebibliography}{57}%
\makeatletter
\providecommand \@ifxundefined [1]{%
 \@ifx{#1\undefined}
}%
\providecommand \@ifnum [1]{%
 \ifnum #1\expandafter \@firstoftwo
 \else \expandafter \@secondoftwo
 \fi
}%
\providecommand \@ifx [1]{%
 \ifx #1\expandafter \@firstoftwo
 \else \expandafter \@secondoftwo
 \fi
}%
\providecommand \natexlab [1]{#1}%
\providecommand \enquote  [1]{``#1''}%
\providecommand \bibnamefont  [1]{#1}%
\providecommand \bibfnamefont [1]{#1}%
\providecommand \citenamefont [1]{#1}%
\providecommand \href@noop [0]{\@secondoftwo}%
\providecommand \href [0]{\begingroup \@sanitize@url \@href}%
\providecommand \@href[1]{\@@startlink{#1}\@@href}%
\providecommand \@@href[1]{\endgroup#1\@@endlink}%
\providecommand \@sanitize@url [0]{\catcode `\\12\catcode `\$12\catcode
  `\&12\catcode `\#12\catcode `\^12\catcode `\_12\catcode `\%12\relax}%
\providecommand \@@startlink[1]{}%
\providecommand \@@endlink[0]{}%
\providecommand \url  [0]{\begingroup\@sanitize@url \@url }%
\providecommand \@url [1]{\endgroup\@href {#1}{\urlprefix }}%
\providecommand \urlprefix  [0]{URL }%
\providecommand \Eprint [0]{\href }%
\providecommand \doibase [0]{https://doi.org/}%
\providecommand \selectlanguage [0]{\@gobble}%
\providecommand \bibinfo  [0]{\@secondoftwo}%
\providecommand \bibfield  [0]{\@secondoftwo}%
\providecommand \translation [1]{[#1]}%
\providecommand \BibitemOpen [0]{}%
\providecommand \bibitemStop [0]{}%
\providecommand \bibitemNoStop [0]{.\EOS\space}%
\providecommand \EOS [0]{\spacefactor3000\relax}%
\providecommand \BibitemShut  [1]{\csname bibitem#1\endcsname}%
\let\auto@bib@innerbib\@empty
\bibitem [{\citenamefont {Battiston}\ \emph {et~al.}(2020)\citenamefont
  {Battiston}, \citenamefont {Cencetti}, \citenamefont {Iacopini},
  \citenamefont {Latora}, \citenamefont {Lucas}, \citenamefont {Patania},
  \citenamefont {Young},\ and\ \citenamefont {Petri}}]{battiston2020networks}%
  \BibitemOpen
  \bibfield  {author} {\bibinfo {author} {\bibfnamefont {F.}~\bibnamefont
  {Battiston}}, \bibinfo {author} {\bibfnamefont {G.}~\bibnamefont {Cencetti}},
  \bibinfo {author} {\bibfnamefont {I.}~\bibnamefont {Iacopini}}, \bibinfo
  {author} {\bibfnamefont {V.}~\bibnamefont {Latora}}, \bibinfo {author}
  {\bibfnamefont {M.}~\bibnamefont {Lucas}}, \bibinfo {author} {\bibfnamefont
  {A.}~\bibnamefont {Patania}}, \bibinfo {author} {\bibfnamefont {J.-G.}\
  \bibnamefont {Young}},\ and\ \bibinfo {author} {\bibfnamefont
  {G.}~\bibnamefont {Petri}},\ }\href@noop {} {\bibfield  {journal} {\bibinfo
  {journal} {Physics Reports}\ }\textbf {\bibinfo {volume} {874}},\ \bibinfo
  {pages} {1} (\bibinfo {year} {2020})}\BibitemShut {NoStop}%
\bibitem [{\citenamefont {Bianconi}(2021)}]{bianconi2021higher}%
  \BibitemOpen
  \bibfield  {author} {\bibinfo {author} {\bibfnamefont {G.}~\bibnamefont
  {Bianconi}},\ }\href@noop {} {\emph {\bibinfo {title} {Higher-order
  networks}}}\ (\bibinfo  {publisher} {Cambridge University Press},\ \bibinfo
  {year} {2021})\BibitemShut {NoStop}%
\bibitem [{\citenamefont {Majhi}\ \emph {et~al.}(2022)\citenamefont {Majhi},
  \citenamefont {Perc},\ and\ \citenamefont {Ghosh}}]{majhi2022dynamics}%
  \BibitemOpen
  \bibfield  {author} {\bibinfo {author} {\bibfnamefont {S.}~\bibnamefont
  {Majhi}}, \bibinfo {author} {\bibfnamefont {M.}~\bibnamefont {Perc}},\ and\
  \bibinfo {author} {\bibfnamefont {D.}~\bibnamefont {Ghosh}},\ }\href@noop {}
  {\bibfield  {journal} {\bibinfo  {journal} {Journal of the Royal Society
  Interface}\ }\textbf {\bibinfo {volume} {19}},\ \bibinfo {pages} {20220043}
  (\bibinfo {year} {2022})}\BibitemShut {NoStop}%
\bibitem [{\citenamefont {Bick}\ \emph {et~al.}(2023)\citenamefont {Bick},
  \citenamefont {Gross}, \citenamefont {Harrington},\ and\ \citenamefont
  {Schaub}}]{bick2023higher}%
  \BibitemOpen
  \bibfield  {author} {\bibinfo {author} {\bibfnamefont {C.}~\bibnamefont
  {Bick}}, \bibinfo {author} {\bibfnamefont {E.}~\bibnamefont {Gross}},
  \bibinfo {author} {\bibfnamefont {H.~A.}\ \bibnamefont {Harrington}},\ and\
  \bibinfo {author} {\bibfnamefont {M.~T.}\ \bibnamefont {Schaub}},\
  }\href@noop {} {\bibfield  {journal} {\bibinfo  {journal} {SIAM Review}\
  }\textbf {\bibinfo {volume} {65}},\ \bibinfo {pages} {686} (\bibinfo {year}
  {2023})}\BibitemShut {NoStop}%
\bibitem [{\citenamefont {Majhi}\ \emph {et~al.}(2025)\citenamefont {Majhi},
  \citenamefont {Ghosh}, \citenamefont {Pal}, \citenamefont {Pal},
  \citenamefont {Pal}, \citenamefont {Ghosh}, \citenamefont {Zavr{\v{s}}nik},\
  and\ \citenamefont {Perc}}]{majhi2024patterns}%
  \BibitemOpen
  \bibfield  {author} {\bibinfo {author} {\bibfnamefont {S.}~\bibnamefont
  {Majhi}}, \bibinfo {author} {\bibfnamefont {S.}~\bibnamefont {Ghosh}},
  \bibinfo {author} {\bibfnamefont {P.~K.}\ \bibnamefont {Pal}}, \bibinfo
  {author} {\bibfnamefont {S.}~\bibnamefont {Pal}}, \bibinfo {author}
  {\bibfnamefont {T.~K.}\ \bibnamefont {Pal}}, \bibinfo {author} {\bibfnamefont
  {D.}~\bibnamefont {Ghosh}}, \bibinfo {author} {\bibfnamefont
  {J.}~\bibnamefont {Zavr{\v{s}}nik}},\ and\ \bibinfo {author} {\bibfnamefont
  {M.}~\bibnamefont {Perc}},\ }\href@noop {} {\bibfield  {journal} {\bibinfo
  {journal} {Physics of Life Reviews}\ }\textbf {\bibinfo {volume} {52}},\
  \bibinfo {pages} {144} (\bibinfo {year} {2025})}\BibitemShut {NoStop}%
\bibitem [{\citenamefont {Kurkin}\ \emph {et~al.}(2024)\citenamefont {Kurkin},
  \citenamefont {Smirnov}, \citenamefont {Paunova}, \citenamefont
  {Kandilarova}, \citenamefont {Stoyanov}, \citenamefont {Mayorova},\ and\
  \citenamefont {Hramov}}]{kurkin2024beyond}%
  \BibitemOpen
  \bibfield  {author} {\bibinfo {author} {\bibfnamefont {S.~A.}\ \bibnamefont
  {Kurkin}}, \bibinfo {author} {\bibfnamefont {N.~M.}\ \bibnamefont {Smirnov}},
  \bibinfo {author} {\bibfnamefont {R.}~\bibnamefont {Paunova}}, \bibinfo
  {author} {\bibfnamefont {S.}~\bibnamefont {Kandilarova}}, \bibinfo {author}
  {\bibfnamefont {D.}~\bibnamefont {Stoyanov}}, \bibinfo {author}
  {\bibfnamefont {L.}~\bibnamefont {Mayorova}},\ and\ \bibinfo {author}
  {\bibfnamefont {A.~E.}\ \bibnamefont {Hramov}},\ }\href@noop {} {\bibfield
  {journal} {\bibinfo  {journal} {IEEE Access}\ }\textbf {\bibinfo {volume}
  {12}},\ \bibinfo {pages} {197168} (\bibinfo {year} {2024})}\BibitemShut
  {NoStop}%
\bibitem [{\citenamefont {Battiston}\ \emph {et~al.}(2021)\citenamefont
  {Battiston}, \citenamefont {Amico}, \citenamefont {Barrat}, \citenamefont
  {Bianconi}, \citenamefont {Ferraz~de Arruda}, \citenamefont {Franceschiello},
  \citenamefont {Iacopini}, \citenamefont {K{\'e}fi}, \citenamefont {Latora},
  \citenamefont {Moreno} \emph {et~al.}}]{battiston2021physics}%
  \BibitemOpen
  \bibfield  {author} {\bibinfo {author} {\bibfnamefont {F.}~\bibnamefont
  {Battiston}}, \bibinfo {author} {\bibfnamefont {E.}~\bibnamefont {Amico}},
  \bibinfo {author} {\bibfnamefont {A.}~\bibnamefont {Barrat}}, \bibinfo
  {author} {\bibfnamefont {G.}~\bibnamefont {Bianconi}}, \bibinfo {author}
  {\bibfnamefont {G.}~\bibnamefont {Ferraz~de Arruda}}, \bibinfo {author}
  {\bibfnamefont {B.}~\bibnamefont {Franceschiello}}, \bibinfo {author}
  {\bibfnamefont {I.}~\bibnamefont {Iacopini}}, \bibinfo {author}
  {\bibfnamefont {S.}~\bibnamefont {K{\'e}fi}}, \bibinfo {author}
  {\bibfnamefont {V.}~\bibnamefont {Latora}}, \bibinfo {author} {\bibfnamefont
  {Y.}~\bibnamefont {Moreno}}, \emph {et~al.},\ }\href@noop {} {\bibfield
  {journal} {\bibinfo  {journal} {Nature Physics}\ }\textbf {\bibinfo {volume}
  {17}},\ \bibinfo {pages} {1093} (\bibinfo {year} {2021})}\BibitemShut
  {NoStop}%
\bibitem [{\citenamefont {Cencetti}\ \emph {et~al.}(2021)\citenamefont
  {Cencetti}, \citenamefont {Battiston}, \citenamefont {Lepri},\ and\
  \citenamefont {Karsai}}]{cencetti2021temporal}%
  \BibitemOpen
  \bibfield  {author} {\bibinfo {author} {\bibfnamefont {G.}~\bibnamefont
  {Cencetti}}, \bibinfo {author} {\bibfnamefont {F.}~\bibnamefont {Battiston}},
  \bibinfo {author} {\bibfnamefont {B.}~\bibnamefont {Lepri}},\ and\ \bibinfo
  {author} {\bibfnamefont {M.}~\bibnamefont {Karsai}},\ }\href@noop {}
  {\bibfield  {journal} {\bibinfo  {journal} {Scientific Reports}\ }\textbf
  {\bibinfo {volume} {11}},\ \bibinfo {pages} {7028} (\bibinfo {year}
  {2021})}\BibitemShut {NoStop}%
\bibitem [{\citenamefont {Alvarez-Rodriguez}\ \emph {et~al.}(2021)\citenamefont
  {Alvarez-Rodriguez}, \citenamefont {Battiston}, \citenamefont {de~Arruda},
  \citenamefont {Moreno}, \citenamefont {Perc},\ and\ \citenamefont
  {Latora}}]{alvarez2021evolutionary}%
  \BibitemOpen
  \bibfield  {author} {\bibinfo {author} {\bibfnamefont {U.}~\bibnamefont
  {Alvarez-Rodriguez}}, \bibinfo {author} {\bibfnamefont {F.}~\bibnamefont
  {Battiston}}, \bibinfo {author} {\bibfnamefont {G.~F.}\ \bibnamefont
  {de~Arruda}}, \bibinfo {author} {\bibfnamefont {Y.}~\bibnamefont {Moreno}},
  \bibinfo {author} {\bibfnamefont {M.}~\bibnamefont {Perc}},\ and\ \bibinfo
  {author} {\bibfnamefont {V.}~\bibnamefont {Latora}},\ }\href@noop {}
  {\bibfield  {journal} {\bibinfo  {journal} {Nature Human Behaviour}\ }\textbf
  {\bibinfo {volume} {5}},\ \bibinfo {pages} {586} (\bibinfo {year}
  {2021})}\BibitemShut {NoStop}%
\bibitem [{\citenamefont {Mill{\'a}n}\ \emph {et~al.}(2021)\citenamefont
  {Mill{\'a}n}, \citenamefont {Ghorbanchian}, \citenamefont {Defenu},
  \citenamefont {Battiston},\ and\ \citenamefont {Bianconi}}]{millan2021local}%
  \BibitemOpen
  \bibfield  {author} {\bibinfo {author} {\bibfnamefont {A.~P.}\ \bibnamefont
  {Mill{\'a}n}}, \bibinfo {author} {\bibfnamefont {R.}~\bibnamefont
  {Ghorbanchian}}, \bibinfo {author} {\bibfnamefont {N.}~\bibnamefont
  {Defenu}}, \bibinfo {author} {\bibfnamefont {F.}~\bibnamefont {Battiston}},\
  and\ \bibinfo {author} {\bibfnamefont {G.}~\bibnamefont {Bianconi}},\
  }\href@noop {} {\bibfield  {journal} {\bibinfo  {journal} {Physical Review
  E}\ }\textbf {\bibinfo {volume} {104}},\ \bibinfo {pages} {054302} (\bibinfo
  {year} {2021})}\BibitemShut {NoStop}%
\bibitem [{\citenamefont {Ferraz~de Arruda}\ \emph {et~al.}(2024)\citenamefont
  {Ferraz~de Arruda}, \citenamefont {Aleta},\ and\ \citenamefont
  {Moreno}}]{ferraz2024contagion}%
  \BibitemOpen
  \bibfield  {author} {\bibinfo {author} {\bibfnamefont {G.}~\bibnamefont
  {Ferraz~de Arruda}}, \bibinfo {author} {\bibfnamefont {A.}~\bibnamefont
  {Aleta}},\ and\ \bibinfo {author} {\bibfnamefont {Y.}~\bibnamefont
  {Moreno}},\ }\href@noop {} {\bibfield  {journal} {\bibinfo  {journal} {Nature
  Reviews Physics}\ }\textbf {\bibinfo {volume} {6}},\ \bibinfo {pages} {468}
  (\bibinfo {year} {2024})}\BibitemShut {NoStop}%
\bibitem [{\citenamefont {Chowdhary}\ \emph {et~al.}(2021)\citenamefont
  {Chowdhary}, \citenamefont {Kumar}, \citenamefont {Cencetti}, \citenamefont
  {Iacopini},\ and\ \citenamefont {Battiston}}]{chowdhary2021simplicial}%
  \BibitemOpen
  \bibfield  {author} {\bibinfo {author} {\bibfnamefont {S.}~\bibnamefont
  {Chowdhary}}, \bibinfo {author} {\bibfnamefont {A.}~\bibnamefont {Kumar}},
  \bibinfo {author} {\bibfnamefont {G.}~\bibnamefont {Cencetti}}, \bibinfo
  {author} {\bibfnamefont {I.}~\bibnamefont {Iacopini}},\ and\ \bibinfo
  {author} {\bibfnamefont {F.}~\bibnamefont {Battiston}},\ }\href@noop {}
  {\bibfield  {journal} {\bibinfo  {journal} {Journal of Physics: Complexity}\
  }\textbf {\bibinfo {volume} {2}},\ \bibinfo {pages} {035019} (\bibinfo {year}
  {2021})}\BibitemShut {NoStop}%
\bibitem [{\citenamefont {Neuh{\"a}user}\ \emph {et~al.}(2021)\citenamefont
  {Neuh{\"a}user}, \citenamefont {Lambiotte},\ and\ \citenamefont
  {Schaub}}]{neuhauser2021consensus}%
  \BibitemOpen
  \bibfield  {author} {\bibinfo {author} {\bibfnamefont {L.}~\bibnamefont
  {Neuh{\"a}user}}, \bibinfo {author} {\bibfnamefont {R.}~\bibnamefont
  {Lambiotte}},\ and\ \bibinfo {author} {\bibfnamefont {M.~T.}\ \bibnamefont
  {Schaub}},\ }\href@noop {} {\bibfield  {journal} {\bibinfo  {journal}
  {Physical Review E}\ }\textbf {\bibinfo {volume} {104}},\ \bibinfo {pages}
  {064305} (\bibinfo {year} {2021})}\BibitemShut {NoStop}%
\bibitem [{\citenamefont {Schawe}\ and\ \citenamefont
  {Hern{\'a}ndez}(2022)}]{schawe2022higher}%
  \BibitemOpen
  \bibfield  {author} {\bibinfo {author} {\bibfnamefont {H.}~\bibnamefont
  {Schawe}}\ and\ \bibinfo {author} {\bibfnamefont {L.}~\bibnamefont
  {Hern{\'a}ndez}},\ }\href@noop {} {\bibfield  {journal} {\bibinfo  {journal}
  {Communications Physics}\ }\textbf {\bibinfo {volume} {5}},\ \bibinfo {pages}
  {32} (\bibinfo {year} {2022})}\BibitemShut {NoStop}%
\bibitem [{\citenamefont {Skardal}\ and\ \citenamefont
  {Arenas}(2020)}]{skardal2020higher}%
  \BibitemOpen
  \bibfield  {author} {\bibinfo {author} {\bibfnamefont {P.~S.}\ \bibnamefont
  {Skardal}}\ and\ \bibinfo {author} {\bibfnamefont {A.}~\bibnamefont
  {Arenas}},\ }\href@noop {} {\bibfield  {journal} {\bibinfo  {journal}
  {Communications Physics}\ }\textbf {\bibinfo {volume} {3}},\ \bibinfo {pages}
  {218} (\bibinfo {year} {2020})}\BibitemShut {NoStop}%
\bibitem [{\citenamefont {Skardal}\ \emph {et~al.}(2021)\citenamefont
  {Skardal}, \citenamefont {Arola-Fern{\'a}ndez}, \citenamefont {Taylor},\ and\
  \citenamefont {Arenas}}]{skardal2021higher}%
  \BibitemOpen
  \bibfield  {author} {\bibinfo {author} {\bibfnamefont {P.~S.}\ \bibnamefont
  {Skardal}}, \bibinfo {author} {\bibfnamefont {L.}~\bibnamefont
  {Arola-Fern{\'a}ndez}}, \bibinfo {author} {\bibfnamefont {D.}~\bibnamefont
  {Taylor}},\ and\ \bibinfo {author} {\bibfnamefont {A.}~\bibnamefont
  {Arenas}},\ }\href@noop {} {\bibfield  {journal} {\bibinfo  {journal}
  {Physical Review Research}\ }\textbf {\bibinfo {volume} {3}},\ \bibinfo
  {pages} {043193} (\bibinfo {year} {2021})}\BibitemShut {NoStop}%
\bibitem [{\citenamefont {Abiad}\ \emph {et~al.}(2026)\citenamefont {Abiad},
  \citenamefont {Arenas}, \citenamefont {Backhausz}, \citenamefont {Balogh},
  \citenamefont {Banerji}, \citenamefont {Barbarossa}, \citenamefont
  {Bianconi}, \citenamefont {Bick}, \citenamefont {Botnan}, \citenamefont
  {Carletti}, \citenamefont {Cavallaro}, \citenamefont {Civilini},
  \citenamefont {Eliassi-Rad}, \citenamefont {Gong}, \citenamefont {Guo},
  \citenamefont {Harrington}, \citenamefont {Jost}, \citenamefont {Krapivsky},
  \citenamefont {Liò}, \citenamefont {MacArthur}, \citenamefont {Mattsson},
  \citenamefont {Mediano}, \citenamefont {Millan}, \citenamefont {Mulas},
  \citenamefont {Patania}, \citenamefont {Petri}, \citenamefont {Rathilal},
  \citenamefont {J~Sánchez-García}, \citenamefont {Scolamiero}, \citenamefont
  {Schaub}, \citenamefont {Sun}, \citenamefont {Tian}, \citenamefont
  {Vaccarino},\ and\ \citenamefont {Xia}}]{Abiad_2026}%
  \BibitemOpen
  \bibfield  {author} {\bibinfo {author} {\bibfnamefont {A.}~\bibnamefont
  {Abiad}}, \bibinfo {author} {\bibfnamefont {A.}~\bibnamefont {Arenas}},
  \bibinfo {author} {\bibfnamefont {\'A.}~\bibnamefont {Backhausz}}, \bibinfo
  {author} {\bibfnamefont {J.}~\bibnamefont {Balogh}}, \bibinfo {author}
  {\bibfnamefont {C.~R.~S.}\ \bibnamefont {Banerji}}, \bibinfo {author}
  {\bibfnamefont {S.}~\bibnamefont {Barbarossa}}, \bibinfo {author}
  {\bibfnamefont {G.}~\bibnamefont {Bianconi}}, \bibinfo {author}
  {\bibfnamefont {C.}~\bibnamefont {Bick}}, \bibinfo {author} {\bibfnamefont
  {M.}~\bibnamefont {Botnan}}, \bibinfo {author} {\bibfnamefont
  {T.}~\bibnamefont {Carletti}}, \bibinfo {author} {\bibfnamefont
  {L.}~\bibnamefont {Cavallaro}}, \bibinfo {author} {\bibfnamefont
  {A.}~\bibnamefont {Civilini}}, \bibinfo {author} {\bibfnamefont
  {T.}~\bibnamefont {Eliassi-Rad}}, \bibinfo {author} {\bibfnamefont
  {X.}~\bibnamefont {Gong}}, \bibinfo {author} {\bibfnamefont {K.}~\bibnamefont
  {Guo}}, \bibinfo {author} {\bibfnamefont {H.}~\bibnamefont {Harrington}},
  \bibinfo {author} {\bibfnamefont {J.}~\bibnamefont {Jost}}, \bibinfo {author}
  {\bibfnamefont {P.~L.}\ \bibnamefont {Krapivsky}}, \bibinfo {author}
  {\bibfnamefont {P.}~\bibnamefont {Liò}}, \bibinfo {author} {\bibfnamefont
  {B.~D.}\ \bibnamefont {MacArthur}}, \bibinfo {author} {\bibfnamefont
  {C.}~\bibnamefont {Mattsson}}, \bibinfo {author} {\bibfnamefont {P.~A.~M.}\
  \bibnamefont {Mediano}}, \bibinfo {author} {\bibfnamefont {A.~P.}\
  \bibnamefont {Millan}}, \bibinfo {author} {\bibfnamefont {R.}~\bibnamefont
  {Mulas}}, \bibinfo {author} {\bibfnamefont {A.}~\bibnamefont {Patania}},
  \bibinfo {author} {\bibfnamefont {G.}~\bibnamefont {Petri}}, \bibinfo
  {author} {\bibfnamefont {C.}~\bibnamefont {Rathilal}}, \bibinfo {author}
  {\bibfnamefont {R.}~\bibnamefont {J~Sánchez-García}}, \bibinfo {author}
  {\bibfnamefont {M.}~\bibnamefont {Scolamiero}}, \bibinfo {author}
  {\bibfnamefont {M.~T.}\ \bibnamefont {Schaub}}, \bibinfo {author}
  {\bibfnamefont {H.}~\bibnamefont {Sun}}, \bibinfo {author} {\bibfnamefont
  {Y.}~\bibnamefont {Tian}}, \bibinfo {author} {\bibfnamefont {F.}~\bibnamefont
  {Vaccarino}},\ and\ \bibinfo {author} {\bibfnamefont {K.}~\bibnamefont
  {Xia}},\ }\href@noop {} {\bibfield  {journal} {\bibinfo  {journal} {Journal
  of Physics: Complexity}\ }\textbf {\bibinfo {volume} {7}},\ \bibinfo {pages}
  {022501} (\bibinfo {year} {2026})}\BibitemShut {NoStop}%
\bibitem [{\citenamefont {Mill{\'a}n}\ \emph {et~al.}(2020)\citenamefont
  {Mill{\'a}n}, \citenamefont {Torres},\ and\ \citenamefont
  {Bianconi}}]{millan2020explosive}%
  \BibitemOpen
  \bibfield  {author} {\bibinfo {author} {\bibfnamefont {A.~P.}\ \bibnamefont
  {Mill{\'a}n}}, \bibinfo {author} {\bibfnamefont {J.~J.}\ \bibnamefont
  {Torres}},\ and\ \bibinfo {author} {\bibfnamefont {G.}~\bibnamefont
  {Bianconi}},\ }\href@noop {} {\bibfield  {journal} {\bibinfo  {journal}
  {Physical Review Letters}\ }\textbf {\bibinfo {volume} {124}},\ \bibinfo
  {pages} {218301} (\bibinfo {year} {2020})}\BibitemShut {NoStop}%
\bibitem [{\citenamefont {Ghorbanchian}\ \emph {et~al.}(2021)\citenamefont
  {Ghorbanchian}, \citenamefont {Restrepo}, \citenamefont {Torres},\ and\
  \citenamefont {Bianconi}}]{ghorbanchian2021higher}%
  \BibitemOpen
  \bibfield  {author} {\bibinfo {author} {\bibfnamefont {R.}~\bibnamefont
  {Ghorbanchian}}, \bibinfo {author} {\bibfnamefont {J.~G.}\ \bibnamefont
  {Restrepo}}, \bibinfo {author} {\bibfnamefont {J.~J.}\ \bibnamefont
  {Torres}},\ and\ \bibinfo {author} {\bibfnamefont {G.}~\bibnamefont
  {Bianconi}},\ }\href@noop {} {\bibfield  {journal} {\bibinfo  {journal}
  {Communications Physics}\ }\textbf {\bibinfo {volume} {4}},\ \bibinfo {pages}
  {120} (\bibinfo {year} {2021})}\BibitemShut {NoStop}%
\bibitem [{\citenamefont {Carletti}\ \emph {et~al.}(2023)\citenamefont
  {Carletti}, \citenamefont {Giambagli},\ and\ \citenamefont
  {Bianconi}}]{carletti2023global}%
  \BibitemOpen
  \bibfield  {author} {\bibinfo {author} {\bibfnamefont {T.}~\bibnamefont
  {Carletti}}, \bibinfo {author} {\bibfnamefont {L.}~\bibnamefont
  {Giambagli}},\ and\ \bibinfo {author} {\bibfnamefont {G.}~\bibnamefont
  {Bianconi}},\ }\href@noop {} {\bibfield  {journal} {\bibinfo  {journal}
  {Physical Review Letters}\ }\textbf {\bibinfo {volume} {130}},\ \bibinfo
  {pages} {187401} (\bibinfo {year} {2023})}\BibitemShut {NoStop}%
\bibitem [{\citenamefont {Giambagli}\ \emph {et~al.}(2022)\citenamefont
  {Giambagli}, \citenamefont {Calmon}, \citenamefont {Muolo}, \citenamefont
  {Carletti},\ and\ \citenamefont {Bianconi}}]{giambagli2022diffusion}%
  \BibitemOpen
  \bibfield  {author} {\bibinfo {author} {\bibfnamefont {L.}~\bibnamefont
  {Giambagli}}, \bibinfo {author} {\bibfnamefont {L.}~\bibnamefont {Calmon}},
  \bibinfo {author} {\bibfnamefont {R.}~\bibnamefont {Muolo}}, \bibinfo
  {author} {\bibfnamefont {T.}~\bibnamefont {Carletti}},\ and\ \bibinfo
  {author} {\bibfnamefont {G.}~\bibnamefont {Bianconi}},\ }\href@noop {}
  {\bibfield  {journal} {\bibinfo  {journal} {Physical Review E}\ }\textbf
  {\bibinfo {volume} {106}},\ \bibinfo {pages} {064314} (\bibinfo {year}
  {2022})}\BibitemShut {NoStop}%
\bibitem [{\citenamefont {Arnaudon}\ \emph {et~al.}(2022)\citenamefont
  {Arnaudon}, \citenamefont {Peach}, \citenamefont {Petri},\ and\ \citenamefont
  {Expert}}]{arnaudon2022connecting}%
  \BibitemOpen
  \bibfield  {author} {\bibinfo {author} {\bibfnamefont {A.}~\bibnamefont
  {Arnaudon}}, \bibinfo {author} {\bibfnamefont {R.~L.}\ \bibnamefont {Peach}},
  \bibinfo {author} {\bibfnamefont {G.}~\bibnamefont {Petri}},\ and\ \bibinfo
  {author} {\bibfnamefont {P.}~\bibnamefont {Expert}},\ }\href@noop {}
  {\bibfield  {journal} {\bibinfo  {journal} {Communications Physics}\ }\textbf
  {\bibinfo {volume} {5}},\ \bibinfo {pages} {211} (\bibinfo {year}
  {2022})}\BibitemShut {NoStop}%
\bibitem [{\citenamefont {Nurisso}\ \emph {et~al.}(2024)\citenamefont
  {Nurisso}, \citenamefont {Arnaudon}, \citenamefont {Lucas}, \citenamefont
  {Peach}, \citenamefont {Expert}, \citenamefont {Vaccarino},\ and\
  \citenamefont {Petri}}]{nurisso2024unified}%
  \BibitemOpen
  \bibfield  {author} {\bibinfo {author} {\bibfnamefont {M.}~\bibnamefont
  {Nurisso}}, \bibinfo {author} {\bibfnamefont {A.}~\bibnamefont {Arnaudon}},
  \bibinfo {author} {\bibfnamefont {M.}~\bibnamefont {Lucas}}, \bibinfo
  {author} {\bibfnamefont {R.~L.}\ \bibnamefont {Peach}}, \bibinfo {author}
  {\bibfnamefont {P.}~\bibnamefont {Expert}}, \bibinfo {author} {\bibfnamefont
  {F.}~\bibnamefont {Vaccarino}},\ and\ \bibinfo {author} {\bibfnamefont
  {G.}~\bibnamefont {Petri}},\ }\href@noop {} {\bibfield  {journal} {\bibinfo
  {journal} {Chaos: An Interdisciplinary Journal of Nonlinear Science}\
  }\textbf {\bibinfo {volume} {34}},\ \bibinfo {pages} {053118} (\bibinfo
  {year} {2024})}\BibitemShut {NoStop}%
\bibitem [{\citenamefont {Calmon}\ \emph
  {et~al.}(2023{\natexlab{a}})\citenamefont {Calmon}, \citenamefont {Schaub},\
  and\ \citenamefont {Bianconi}}]{calmon2023dirac}%
  \BibitemOpen
  \bibfield  {author} {\bibinfo {author} {\bibfnamefont {L.}~\bibnamefont
  {Calmon}}, \bibinfo {author} {\bibfnamefont {M.~T.}\ \bibnamefont {Schaub}},\
  and\ \bibinfo {author} {\bibfnamefont {G.}~\bibnamefont {Bianconi}},\
  }\href@noop {} {\bibfield  {journal} {\bibinfo  {journal} {New Journal of
  Physics}\ }\textbf {\bibinfo {volume} {25}},\ \bibinfo {pages} {093013}
  (\bibinfo {year} {2023}{\natexlab{a}})}\BibitemShut {NoStop}%
\bibitem [{\citenamefont {Calmon}\ \emph
  {et~al.}(2023{\natexlab{b}})\citenamefont {Calmon}, \citenamefont
  {Krishnagopal},\ and\ \citenamefont {Bianconi}}]{calmon2023local}%
  \BibitemOpen
  \bibfield  {author} {\bibinfo {author} {\bibfnamefont {L.}~\bibnamefont
  {Calmon}}, \bibinfo {author} {\bibfnamefont {S.}~\bibnamefont
  {Krishnagopal}},\ and\ \bibinfo {author} {\bibfnamefont {G.}~\bibnamefont
  {Bianconi}},\ }\href@noop {} {\bibfield  {journal} {\bibinfo  {journal}
  {Chaos: An Interdisciplinary Journal of Nonlinear Science}\ }\textbf
  {\bibinfo {volume} {33}},\ \bibinfo {pages} {033117} (\bibinfo {year}
  {2023}{\natexlab{b}})}\BibitemShut {NoStop}%
\bibitem [{\citenamefont {Torres}\ and\ \citenamefont
  {Bianconi}(2020)}]{torres2020simplicial}%
  \BibitemOpen
  \bibfield  {author} {\bibinfo {author} {\bibfnamefont {J.~J.}\ \bibnamefont
  {Torres}}\ and\ \bibinfo {author} {\bibfnamefont {G.}~\bibnamefont
  {Bianconi}},\ }\href@noop {} {\bibfield  {journal} {\bibinfo  {journal}
  {Journal of Physics: Complexity}\ }\textbf {\bibinfo {volume} {1}},\ \bibinfo
  {pages} {015002} (\bibinfo {year} {2020})}\BibitemShut {NoStop}%
\bibitem [{\citenamefont {Krishnagopal}\ and\ \citenamefont
  {Bianconi}(2023)}]{krishnagopal2023topology}%
  \BibitemOpen
  \bibfield  {author} {\bibinfo {author} {\bibfnamefont {S.}~\bibnamefont
  {Krishnagopal}}\ and\ \bibinfo {author} {\bibfnamefont {G.}~\bibnamefont
  {Bianconi}},\ }\href@noop {} {\bibfield  {journal} {\bibinfo  {journal}
  {Chaos, Solitons \& Fractals}\ }\textbf {\bibinfo {volume} {177}},\ \bibinfo
  {pages} {114296} (\bibinfo {year} {2023})}\BibitemShut {NoStop}%
\bibitem [{\citenamefont {Gong}\ \emph {et~al.}(2024)\citenamefont {Gong},
  \citenamefont {Higham}, \citenamefont {Zygalakis},\ and\ \citenamefont
  {Bianconi}}]{gong2024higher}%
  \BibitemOpen
  \bibfield  {author} {\bibinfo {author} {\bibfnamefont {X.}~\bibnamefont
  {Gong}}, \bibinfo {author} {\bibfnamefont {D.~J.}\ \bibnamefont {Higham}},
  \bibinfo {author} {\bibfnamefont {K.}~\bibnamefont {Zygalakis}},\ and\
  \bibinfo {author} {\bibfnamefont {G.}~\bibnamefont {Bianconi}},\ }\href@noop
  {} {\bibfield  {journal} {\bibinfo  {journal} {Journal of Physics:
  Complexity}\ }\textbf {\bibinfo {volume} {5}},\ \bibinfo {pages} {015022}
  (\bibinfo {year} {2024})}\BibitemShut {NoStop}%
\bibitem [{\citenamefont {Muolo}\ \emph {et~al.}(2024)\citenamefont {Muolo},
  \citenamefont {Carletti},\ and\ \citenamefont {Bianconi}}]{muolo2024three}%
  \BibitemOpen
  \bibfield  {author} {\bibinfo {author} {\bibfnamefont {R.}~\bibnamefont
  {Muolo}}, \bibinfo {author} {\bibfnamefont {T.}~\bibnamefont {Carletti}},\
  and\ \bibinfo {author} {\bibfnamefont {G.}~\bibnamefont {Bianconi}},\
  }\href@noop {} {\bibfield  {journal} {\bibinfo  {journal} {Chaos, Solitons \&
  Fractals}\ }\textbf {\bibinfo {volume} {178}},\ \bibinfo {pages} {114312}
  (\bibinfo {year} {2024})}\BibitemShut {NoStop}%
\bibitem [{\citenamefont {Schaub}\ \emph {et~al.}(2021)\citenamefont {Schaub},
  \citenamefont {Zhu}, \citenamefont {Seby}, \citenamefont {Roddenberry},\ and\
  \citenamefont {Segarra}}]{schaub2021signal}%
  \BibitemOpen
  \bibfield  {author} {\bibinfo {author} {\bibfnamefont {M.~T.}\ \bibnamefont
  {Schaub}}, \bibinfo {author} {\bibfnamefont {Y.}~\bibnamefont {Zhu}},
  \bibinfo {author} {\bibfnamefont {J.-B.}\ \bibnamefont {Seby}}, \bibinfo
  {author} {\bibfnamefont {T.~M.}\ \bibnamefont {Roddenberry}},\ and\ \bibinfo
  {author} {\bibfnamefont {S.}~\bibnamefont {Segarra}},\ }\href@noop {}
  {\bibfield  {journal} {\bibinfo  {journal} {Signal Processing}\ }\textbf
  {\bibinfo {volume} {187}},\ \bibinfo {pages} {108149} (\bibinfo {year}
  {2021})}\BibitemShut {NoStop}%
\bibitem [{\citenamefont {Barbarossa}\ and\ \citenamefont
  {Sardellitti}(2020)}]{barbarossa2020topological}%
  \BibitemOpen
  \bibfield  {author} {\bibinfo {author} {\bibfnamefont {S.}~\bibnamefont
  {Barbarossa}}\ and\ \bibinfo {author} {\bibfnamefont {S.}~\bibnamefont
  {Sardellitti}},\ }\href@noop {} {\bibfield  {journal} {\bibinfo  {journal}
  {IEEE Transactions on Signal Processing}\ }\textbf {\bibinfo {volume} {68}},\
  \bibinfo {pages} {2992} (\bibinfo {year} {2020})}\BibitemShut {NoStop}%
\bibitem [{\citenamefont {Ziegler}\ \emph {et~al.}(2022)\citenamefont
  {Ziegler}, \citenamefont {Skardal}, \citenamefont {Dutta},\ and\
  \citenamefont {Taylor}}]{ziegler2022balanced}%
  \BibitemOpen
  \bibfield  {author} {\bibinfo {author} {\bibfnamefont {C.}~\bibnamefont
  {Ziegler}}, \bibinfo {author} {\bibfnamefont {P.~S.}\ \bibnamefont
  {Skardal}}, \bibinfo {author} {\bibfnamefont {H.}~\bibnamefont {Dutta}},\
  and\ \bibinfo {author} {\bibfnamefont {D.}~\bibnamefont {Taylor}},\
  }\href@noop {} {\bibfield  {journal} {\bibinfo  {journal} {Chaos: An
  Interdisciplinary Journal of Nonlinear Science}\ }\textbf {\bibinfo {volume}
  {32}},\ \bibinfo {pages} {023128} (\bibinfo {year} {2022})}\BibitemShut
  {NoStop}%
\bibitem [{\citenamefont {Mill{\'a}n}\ \emph {et~al.}(2025)\citenamefont
  {Mill{\'a}n}, \citenamefont {Sun}, \citenamefont {Giambagli}, \citenamefont
  {Muolo}, \citenamefont {Carletti}, \citenamefont {Torres}, \citenamefont
  {Radicchi}, \citenamefont {Kurths},\ and\ \citenamefont
  {Bianconi}}]{millan2025topology}%
  \BibitemOpen
  \bibfield  {author} {\bibinfo {author} {\bibfnamefont {A.~P.}\ \bibnamefont
  {Mill{\'a}n}}, \bibinfo {author} {\bibfnamefont {H.}~\bibnamefont {Sun}},
  \bibinfo {author} {\bibfnamefont {L.}~\bibnamefont {Giambagli}}, \bibinfo
  {author} {\bibfnamefont {R.}~\bibnamefont {Muolo}}, \bibinfo {author}
  {\bibfnamefont {T.}~\bibnamefont {Carletti}}, \bibinfo {author}
  {\bibfnamefont {J.~J.}\ \bibnamefont {Torres}}, \bibinfo {author}
  {\bibfnamefont {F.}~\bibnamefont {Radicchi}}, \bibinfo {author}
  {\bibfnamefont {J.}~\bibnamefont {Kurths}},\ and\ \bibinfo {author}
  {\bibfnamefont {G.}~\bibnamefont {Bianconi}},\ }\href@noop {} {\bibfield
  {journal} {\bibinfo  {journal} {Nature Physics}\ }\textbf {\bibinfo {volume}
  {21}},\ \bibinfo {pages} {353–361} (\bibinfo {year} {2025})}\BibitemShut
  {NoStop}%
\bibitem [{\citenamefont {Katifori}\ \emph {et~al.}(2010)\citenamefont
  {Katifori}, \citenamefont {Sz{\"o}ll{\H{o}}si},\ and\ \citenamefont
  {Magnasco}}]{katifori2010damage}%
  \BibitemOpen
  \bibfield  {author} {\bibinfo {author} {\bibfnamefont {E.}~\bibnamefont
  {Katifori}}, \bibinfo {author} {\bibfnamefont {G.~J.}\ \bibnamefont
  {Sz{\"o}ll{\H{o}}si}},\ and\ \bibinfo {author} {\bibfnamefont {M.~O.}\
  \bibnamefont {Magnasco}},\ }\href@noop {} {\bibfield  {journal} {\bibinfo
  {journal} {Physical Review Letters}\ }\textbf {\bibinfo {volume} {104}},\
  \bibinfo {pages} {048704} (\bibinfo {year} {2010})}\BibitemShut {NoStop}%
\bibitem [{\citenamefont {Astarita}(2002)}]{astarita2002node}%
  \BibitemOpen
  \bibfield  {author} {\bibinfo {author} {\bibfnamefont {V.}~\bibnamefont
  {Astarita}},\ }\href@noop {} {\bibfield  {journal} {\bibinfo  {journal}
  {Mathematical and Computer Modelling}\ }\textbf {\bibinfo {volume} {35}},\
  \bibinfo {pages} {643} (\bibinfo {year} {2002})}\BibitemShut {NoStop}%
\bibitem [{\citenamefont {Tadi{\'c}}\ \emph {et~al.}(2007)\citenamefont
  {Tadi{\'c}}, \citenamefont {Rodgers},\ and\ \citenamefont
  {Thurner}}]{tadic2007transport}%
  \BibitemOpen
  \bibfield  {author} {\bibinfo {author} {\bibfnamefont {B.}~\bibnamefont
  {Tadi{\'c}}}, \bibinfo {author} {\bibfnamefont {G.}~\bibnamefont {Rodgers}},\
  and\ \bibinfo {author} {\bibfnamefont {S.}~\bibnamefont {Thurner}},\
  }\href@noop {} {\bibfield  {journal} {\bibinfo  {journal} {International
  Journal of Bifurcation and Chaos}\ }\textbf {\bibinfo {volume} {17}},\
  \bibinfo {pages} {2363} (\bibinfo {year} {2007})}\BibitemShut {NoStop}%
\bibitem [{\citenamefont {D{\"o}rfler}\ \emph {et~al.}(2013)\citenamefont
  {D{\"o}rfler}, \citenamefont {Chertkov},\ and\ \citenamefont
  {Bullo}}]{dorfler2013synchronization}%
  \BibitemOpen
  \bibfield  {author} {\bibinfo {author} {\bibfnamefont {F.}~\bibnamefont
  {D{\"o}rfler}}, \bibinfo {author} {\bibfnamefont {M.}~\bibnamefont
  {Chertkov}},\ and\ \bibinfo {author} {\bibfnamefont {F.}~\bibnamefont
  {Bullo}},\ }\href@noop {} {\bibfield  {journal} {\bibinfo  {journal}
  {Proceedings of the National Academy of Sciences}\ }\textbf {\bibinfo
  {volume} {110}},\ \bibinfo {pages} {2005} (\bibinfo {year}
  {2013})}\BibitemShut {NoStop}%
\bibitem [{\citenamefont {Faskowitz}\ \emph {et~al.}(2022)\citenamefont
  {Faskowitz}, \citenamefont {Betzel},\ and\ \citenamefont
  {Sporns}}]{faskowitz2022edges}%
  \BibitemOpen
  \bibfield  {author} {\bibinfo {author} {\bibfnamefont {J.}~\bibnamefont
  {Faskowitz}}, \bibinfo {author} {\bibfnamefont {R.~F.}\ \bibnamefont
  {Betzel}},\ and\ \bibinfo {author} {\bibfnamefont {O.}~\bibnamefont
  {Sporns}},\ }\href@noop {} {\bibfield  {journal} {\bibinfo  {journal}
  {Network Neuroscience}\ }\textbf {\bibinfo {volume} {6}},\ \bibinfo {pages}
  {1} (\bibinfo {year} {2022})}\BibitemShut {NoStop}%
\bibitem [{\citenamefont {Menesse}\ \emph {et~al.}(2026)\citenamefont
  {Menesse}, \citenamefont {Mill{\'a}n},\ and\ \citenamefont
  {Torres}}]{menesse2025astrocyte}%
  \BibitemOpen
  \bibfield  {author} {\bibinfo {author} {\bibfnamefont {G.}~\bibnamefont
  {Menesse}}, \bibinfo {author} {\bibfnamefont {A.~P.}\ \bibnamefont
  {Mill{\'a}n}},\ and\ \bibinfo {author} {\bibfnamefont {J.~J.}\ \bibnamefont
  {Torres}},\ }\href@noop {} {\bibfield  {journal} {\bibinfo  {journal}
  {Communications Biology}\ }\textbf {\bibinfo {volume} {9}},\ \bibinfo {pages}
  {684} (\bibinfo {year} {2026})}\BibitemShut {NoStop}%
\bibitem [{\citenamefont {Sizemore}\ \emph {et~al.}(2018)\citenamefont
  {Sizemore}, \citenamefont {Giusti}, \citenamefont {Kahn}, \citenamefont
  {Vettel}, \citenamefont {Betzel},\ and\ \citenamefont
  {Bassett}}]{sizemore2018cliques}%
  \BibitemOpen
  \bibfield  {author} {\bibinfo {author} {\bibfnamefont {A.~E.}\ \bibnamefont
  {Sizemore}}, \bibinfo {author} {\bibfnamefont {C.}~\bibnamefont {Giusti}},
  \bibinfo {author} {\bibfnamefont {A.}~\bibnamefont {Kahn}}, \bibinfo {author}
  {\bibfnamefont {J.~M.}\ \bibnamefont {Vettel}}, \bibinfo {author}
  {\bibfnamefont {R.~F.}\ \bibnamefont {Betzel}},\ and\ \bibinfo {author}
  {\bibfnamefont {D.~S.}\ \bibnamefont {Bassett}},\ }\href@noop {} {\bibfield
  {journal} {\bibinfo  {journal} {Journal of Computational Neuroscience}\
  }\textbf {\bibinfo {volume} {44}},\ \bibinfo {pages} {115} (\bibinfo {year}
  {2018})}\BibitemShut {NoStop}%
\bibitem [{\citenamefont {Iacopini}\ \emph {et~al.}(2019)\citenamefont
  {Iacopini}, \citenamefont {Petri}, \citenamefont {Barrat},\ and\
  \citenamefont {Latora}}]{iacopini2019simplicial}%
  \BibitemOpen
  \bibfield  {author} {\bibinfo {author} {\bibfnamefont {I.}~\bibnamefont
  {Iacopini}}, \bibinfo {author} {\bibfnamefont {G.}~\bibnamefont {Petri}},
  \bibinfo {author} {\bibfnamefont {A.}~\bibnamefont {Barrat}},\ and\ \bibinfo
  {author} {\bibfnamefont {V.}~\bibnamefont {Latora}},\ }\href@noop {}
  {\bibfield  {journal} {\bibinfo  {journal} {Nature Communications}\ }\textbf
  {\bibinfo {volume} {10}},\ \bibinfo {pages} {2485} (\bibinfo {year}
  {2019})}\BibitemShut {NoStop}%
\bibitem [{\citenamefont {Schaub}\ \emph {et~al.}(2020)\citenamefont {Schaub},
  \citenamefont {Benson}, \citenamefont {Horn}, \citenamefont {Lippner},\ and\
  \citenamefont {Jadbabaie}}]{schaub2020random}%
  \BibitemOpen
  \bibfield  {author} {\bibinfo {author} {\bibfnamefont {M.~T.}\ \bibnamefont
  {Schaub}}, \bibinfo {author} {\bibfnamefont {A.~R.}\ \bibnamefont {Benson}},
  \bibinfo {author} {\bibfnamefont {P.}~\bibnamefont {Horn}}, \bibinfo {author}
  {\bibfnamefont {G.}~\bibnamefont {Lippner}},\ and\ \bibinfo {author}
  {\bibfnamefont {A.}~\bibnamefont {Jadbabaie}},\ }\href@noop {} {\bibfield
  {journal} {\bibinfo  {journal} {SIAM Review}\ }\textbf {\bibinfo {volume}
  {62}},\ \bibinfo {pages} {353} (\bibinfo {year} {2020})}\BibitemShut
  {NoStop}%
\bibitem [{\citenamefont {Wang}\ \emph {et~al.}(2024)\citenamefont {Wang},
  \citenamefont {Muolo}, \citenamefont {Carletti},\ and\ \citenamefont
  {Bianconi}}]{wang2024global}%
  \BibitemOpen
  \bibfield  {author} {\bibinfo {author} {\bibfnamefont {R.}~\bibnamefont
  {Wang}}, \bibinfo {author} {\bibfnamefont {R.}~\bibnamefont {Muolo}},
  \bibinfo {author} {\bibfnamefont {T.}~\bibnamefont {Carletti}},\ and\
  \bibinfo {author} {\bibfnamefont {G.}~\bibnamefont {Bianconi}},\ }\href@noop
  {} {\bibfield  {journal} {\bibinfo  {journal} {Physical Review E}\ }\textbf
  {\bibinfo {volume} {110}},\ \bibinfo {pages} {014307} (\bibinfo {year}
  {2024})}\BibitemShut {NoStop}%
\bibitem [{\citenamefont {Li}\ \emph {et~al.}(2023)\citenamefont {Li},
  \citenamefont {Shi},\ and\ \citenamefont {Li}}]{li2023synchronization}%
  \BibitemOpen
  \bibfield  {author} {\bibinfo {author} {\bibfnamefont {K.}~\bibnamefont
  {Li}}, \bibinfo {author} {\bibfnamefont {T.}~\bibnamefont {Shi}},\ and\
  \bibinfo {author} {\bibfnamefont {X.}~\bibnamefont {Li}},\ }\href@noop {}
  {\bibfield  {journal} {\bibinfo  {journal} {IEEE Transactions on Network
  Science and Engineering}\ }\textbf {\bibinfo {volume} {11}},\ \bibinfo
  {pages} {1124} (\bibinfo {year} {2023})}\BibitemShut {NoStop}%
\bibitem [{\citenamefont {Pecora}\ and\ \citenamefont
  {Carroll}(1998)}]{pecora1998master}%
  \BibitemOpen
  \bibfield  {author} {\bibinfo {author} {\bibfnamefont {L.~M.}\ \bibnamefont
  {Pecora}}\ and\ \bibinfo {author} {\bibfnamefont {T.~L.}\ \bibnamefont
  {Carroll}},\ }\href@noop {} {\bibfield  {journal} {\bibinfo  {journal}
  {Physical Review Letters}\ }\textbf {\bibinfo {volume} {80}},\ \bibinfo
  {pages} {2109} (\bibinfo {year} {1998})}\BibitemShut {NoStop}%
\bibitem [{\citenamefont {Barahona}\ and\ \citenamefont
  {Pecora}(2002)}]{barahona2002synchronization}%
  \BibitemOpen
  \bibfield  {author} {\bibinfo {author} {\bibfnamefont {M.}~\bibnamefont
  {Barahona}}\ and\ \bibinfo {author} {\bibfnamefont {L.~M.}\ \bibnamefont
  {Pecora}},\ }\href@noop {} {\bibfield  {journal} {\bibinfo  {journal}
  {Physical Review Letters}\ }\textbf {\bibinfo {volume} {89}},\ \bibinfo
  {pages} {054101} (\bibinfo {year} {2002})}\BibitemShut {NoStop}%
\bibitem [{\citenamefont {Selivanov}\ \emph {et~al.}(2012)\citenamefont
  {Selivanov}, \citenamefont {Lehnert}, \citenamefont {Dahms}, \citenamefont
  {H{\"o}vel}, \citenamefont {Fradkov},\ and\ \citenamefont
  {Sch{\"o}ll}}]{selivanov2012adaptive}%
  \BibitemOpen
  \bibfield  {author} {\bibinfo {author} {\bibfnamefont {A.~A.}\ \bibnamefont
  {Selivanov}}, \bibinfo {author} {\bibfnamefont {J.}~\bibnamefont {Lehnert}},
  \bibinfo {author} {\bibfnamefont {T.}~\bibnamefont {Dahms}}, \bibinfo
  {author} {\bibfnamefont {P.}~\bibnamefont {H{\"o}vel}}, \bibinfo {author}
  {\bibfnamefont {A.~L.}\ \bibnamefont {Fradkov}},\ and\ \bibinfo {author}
  {\bibfnamefont {E.}~\bibnamefont {Sch{\"o}ll}},\ }\href@noop {} {\bibfield
  {journal} {\bibinfo  {journal} {Physical Review E}\ }\textbf {\bibinfo
  {volume} {85}},\ \bibinfo {pages} {016201} (\bibinfo {year}
  {2012})}\BibitemShut {NoStop}%
\bibitem [{\citenamefont {Nakao}(2014)}]{Nakao20142411}%
  \BibitemOpen
  \bibfield  {author} {\bibinfo {author} {\bibfnamefont {H.}~\bibnamefont
  {Nakao}},\ }\href@noop {} {\bibfield  {journal} {\bibinfo  {journal}
  {European Physical Journal: Special Topics}\ }\textbf {\bibinfo {volume}
  {223}},\ \bibinfo {pages} {2411} (\bibinfo {year} {2014})}\BibitemShut
  {NoStop}%
\bibitem [{\citenamefont {{Di Patti}}\ \emph {et~al.}(2018)\citenamefont {{Di
  Patti}}, \citenamefont {Fanelli}, \citenamefont {Miele},\ and\ \citenamefont
  {Carletti}}]{DIPATTI2018447}%
  \BibitemOpen
  \bibfield  {author} {\bibinfo {author} {\bibfnamefont {F.}~\bibnamefont {{Di
  Patti}}}, \bibinfo {author} {\bibfnamefont {D.}~\bibnamefont {Fanelli}},
  \bibinfo {author} {\bibfnamefont {F.}~\bibnamefont {Miele}},\ and\ \bibinfo
  {author} {\bibfnamefont {T.}~\bibnamefont {Carletti}},\ }\href@noop {}
  {\bibfield  {journal} {\bibinfo  {journal} {Communications in Nonlinear
  Science and Numerical Simulation}\ }\textbf {\bibinfo {volume} {56}},\
  \bibinfo {pages} {447} (\bibinfo {year} {2018})}\BibitemShut {NoStop}%
\bibitem [{\citenamefont {Segnou}\ \emph {et~al.}(2026)\citenamefont {Segnou},
  \citenamefont {Muolo}, \citenamefont {Dorchain}, \citenamefont {Nakao},\ and\
  \citenamefont {Carletti}}]{SegnouMDNC2026}%
  \BibitemOpen
  \bibfield  {author} {\bibinfo {author} {\bibfnamefont {W.}~\bibnamefont
  {Segnou}}, \bibinfo {author} {\bibfnamefont {R.}~\bibnamefont {Muolo}},
  \bibinfo {author} {\bibfnamefont {M.}~\bibnamefont {Dorchain}}, \bibinfo
  {author} {\bibfnamefont {H.}~\bibnamefont {Nakao}},\ and\ \bibinfo {author}
  {\bibfnamefont {T.}~\bibnamefont {Carletti}},\ }\href@noop {} {\bibfield
  {journal} {\bibinfo  {journal} {Proceedings of the Royal Society A:
  Mathematical, Physical and Engineering Sciences}\ }\textbf {\bibinfo {volume}
  {482}},\ \bibinfo {pages} {20250907} (\bibinfo {year} {2026})}\BibitemShut
  {NoStop}%
\bibitem [{\citenamefont {Hoppe}\ \emph {et~al.}(2025)\citenamefont {Hoppe},
  \citenamefont {Grande},\ and\ \citenamefont {Schaub}}]{hoppe2025}%
  \BibitemOpen
  \bibfield  {author} {\bibinfo {author} {\bibfnamefont {J.}~\bibnamefont
  {Hoppe}}, \bibinfo {author} {\bibfnamefont {V.~P.}\ \bibnamefont {Grande}},\
  and\ \bibinfo {author} {\bibfnamefont {M.~T.}\ \bibnamefont {Schaub}},\
  }\href@noop {} {\bibfield  {journal} {\bibinfo  {journal} {arXiv preprint
  arXiv:2506.09726}\ } (\bibinfo {year} {2025})}\BibitemShut {NoStop}%
\bibitem [{Note1()}]{Note1}%
  \BibitemOpen
  \bibinfo {note} {Because in the following we will be interested in the
  dynamics of $k$-simplices (or $k$-cells) for a fixed $k$, to lighten the
  notations we decided to denote by $x_i$ the $d$-dimensional $k$-simplex (or
  $k$-cell) instead of the more complete notation $x_i^{(k)}$.}\BibitemShut
  {Stop}%
\bibitem [{Note2()}]{Note2}%
  \BibitemOpen
  \bibinfo {note} {Let us however observe that if condition~\protect \eqref
  {eq:condLkU0} holds true, then one can always reorient the $k$-simplexes
  associated to the negative components of ${\protect \bf U}$ to eventually
  deal with the vector ${\protect \bf u}=(1,...,1)^\top $ also for $k\geq
  1$.}\BibitemShut {Stop}%
\bibitem [{Note3()}]{Note3}%
  \BibitemOpen
  \bibinfo {note} {Let us observe the we here use the lighter notation $w_\ell
  $, instead of the more explicit one, $w^{(k)}_\ell $, because the dimension
  of the complex is fixed to a given $k$.}\BibitemShut {Stop}%
\bibitem [{\citenamefont {Carletti}\ and\ \citenamefont
  {Fanelli}(2022)}]{carlettifanelli2022}%
  \BibitemOpen
  \bibfield  {author} {\bibinfo {author} {\bibfnamefont {T.}~\bibnamefont
  {Carletti}}\ and\ \bibinfo {author} {\bibfnamefont {D.}~\bibnamefont
  {Fanelli}},\ }\href@noop {} {\bibfield  {journal} {\bibinfo  {journal}
  {Chaos, Solitons \& Fractals}\ }\textbf {\bibinfo {volume} {159}},\ \bibinfo
  {pages} {112180} (\bibinfo {year} {2022})}\BibitemShut {NoStop}%
\bibitem [{\citenamefont {Febbe}\ \emph {et~al.}(2026)\citenamefont {Febbe},
  \citenamefont {Fanelli},\ and\ \citenamefont {Carletti}}]{febbe2026}%
  \BibitemOpen
  \bibfield  {author} {\bibinfo {author} {\bibfnamefont {D.}~\bibnamefont
  {Febbe}}, \bibinfo {author} {\bibfnamefont {D.}~\bibnamefont {Fanelli}},\
  and\ \bibinfo {author} {\bibfnamefont {T.}~\bibnamefont {Carletti}},\
  }\href@noop {} {\bibfield  {journal} {\bibinfo  {journal} {arXiv preprint
  arXiv:2601.16086}\ } (\bibinfo {year} {2026})}\BibitemShut {NoStop}%
\bibitem [{Web()}]{Web}%
  \BibitemOpen
  \href@noop {} {}\bibinfo {howpublished}
  {\url{https://github.com/Palash1996-math/Master-stability-theory-for-topological-signals-with-general-coupling.git}.}\BibitemShut
  {Stop}%
\end{thebibliography}%

\end{document}